\documentclass[a4paper,11pt]{article}

\usepackage{listings}    
\usepackage{csquotes}
\usepackage{xcolor}
\usepackage{comment}

\usepackage{amsmath,amsfonts,amssymb}

\def\vb{{\bar{v}}}
\def\uij{\overline{v'_iv'_j}}
\def\e{\varepsilon}

\def\23{{\frac{2}{3}}}
\def\43{{\frac{4}{3}}}
\def\a{\alpha}
\def\pycalcr{\textbf{pyCALC-RANS}}
\def\pycalc{\textbf{pyCALC-LES}}
\def\kompinn{$k-\omega$-PINN-NN}
\def\earsmnn{EARSM-PINN-NN}
\def\earsmlowre{Low-Re EARSM}
\def\reich{{Reichardt's law}}
\def\f13{{\frac{1}{3}}}

\def\dudysq{\left(\frac{\partial\bar{v}^*_1}{\partial x_2}\right)^2}
\def\dudys{\frac{\partial\bar{v}^*_1}{\partial x_2}}

\def\dudy{\frac{\D \vb_1}{\D x_2}}
\def\12{{\frac{1}{2}}} 
\def\uu{\overline{v_1^{\prime 2}}}
\def\uv{\overline{v'_1 v'_2}}
\def\vv{\overline{v_2^{\prime 2}}}
\def\V2{v^2}
\def\ww{\overline{v_3^{\prime 2}}}

\usepackage{tikz,xifthen}
\usetikzlibrary{patterns}
\usepackage{pgfplots}

\usepackage{subcaption}

\usepackage[hyphens]{url}  

\makeatletter
\pgfarrowsdeclare{myarrow}{myarrow}{
\pgfarrowsleftextend{-5\pgflinewidth}
\pgfarrowsrightextend{5\pgflinewidth}
}
{
            \newlength\pgf@my@length
            \pgf@my@length = 1cm
            \divide \pgf@my@length by 16
            \pgfpathmoveto{\pgfpoint{-.7\pgf@my@length}{0pt}}
            \pgfpathlineto{\pgfpoint{-.7\pgf@my@length}{-.8\pgf@my@length}}
            \pgfpathlineto{\pgfpoint{1\pgf@my@length}{0pt}}
            \pgfpathlineto{\pgfpoint{-.7\pgf@my@length}{.8\pgf@my@length}}
            \pgfpathlineto{\pgfpoint{-.7\pgf@my@length}{0pt}}
            \pgfusepathqfillstroke
}
\makeatother

\def\solidline{\textcolor{blue}{\protect\rule[0.15\baselineskip]{0.6cm}{1.5pt}}\hspace*{0.1cm}}

\def\solidredline{\textcolor{red}{\protect\rule[0.15\baselineskip]{0.6cm}{1.5pt}}\hspace*{0.1cm}}

\def\dashedline{\textcolor{red}{\protect\rule[0.15\baselineskip]{0.2cm}{1.5pt}}%
\hspace*{0.1cm}\textcolor{red}{\protect\rule[0.15\baselineskip]{0.2cm}{1.5pt}}\hspace*{0.1cm}}

\def\dashedblueline{\textcolor{blue}{\protect\rule[0.15\baselineskip]{0.2cm}{2.5pt}}%
\hspace*{0.1cm}\textcolor{blue}{\protect\rule[0.15\baselineskip]{0.2cm}{2.5pt}}\hspace*{0.1cm}}

\def\dashedblackline{\textcolor{black}{\protect\rule[0.15\baselineskip]{0.2cm}{2.5pt}}%
\hspace*{0.1cm}\textcolor{black}{\protect\rule[0.15\baselineskip]{0.2cm}{2.5pt}}\hspace*{0.1cm}}

\def\dashdottedline{\textcolor{black}{\protect\rule[0.15\baselineskip]{0.2cm}{1.5pt}}%
\hspace*{0.1cm}\textcolor{black}{\protect\rule[0.15\baselineskip]{0.05cm}{1.5pt}}%
\hspace*{0.1cm}\textcolor{black}{\protect\rule[0.15\baselineskip]{0.2cm}{1.5pt}}\hspace*{0.1cm}}

\usepackage{listofitems} 
\usetikzlibrary{arrows.meta} 
\usepackage[outline]{contour} 
\contourlength{1.4pt}
\tikzset{>=latex} 
\usepackage{xcolor}
\colorlet{myred}{red!80!black}
\colorlet{myblue}{blue!80!black}
\colorlet{mygreen}{green!60!black}
\colorlet{myorange}{orange!70!red!60!black}
\colorlet{mydarkred}{red!30!black}
\colorlet{mydarkblue}{blue!40!black}
\colorlet{mydarkgreen}{green!30!black}
\tikzstyle{node}=[thick,circle,draw=myblue,minimum size=22,inner sep=0.5,outer sep=0.6]
\tikzstyle{node in}=[node,green!20!black,draw=mygreen!30!black,fill=mygreen!25]
\tikzstyle{node hidden}=[node,blue!20!black,draw=myblue!30!black,fill=myblue!20]
\tikzstyle{node convol}=[node,orange!20!black,draw=myorange!30!black,fill=myorange!20]
\tikzstyle{node out}=[node,red!20!black,draw=myred!30!black,fill=myred!20]
\tikzstyle{connect}=[thick,mydarkblue] 
\tikzstyle{connect arrow}=[-{Latex[length=4,width=3.5]},thick,mydarkblue,shorten <=0.5,shorten >=1]
\tikzset{ 
  node 1/.style={node in},
  node 2/.style={node hidden},
  node 3/.style={node out},
}

\usepackage[numbers]{natbib}
\usepackage[colorlinks=true,linkcolor=blue,anchorcolor=blue,urlcolor=blue,citecolor=blue]{hyperref}
\usepackage{lipsum}
\usepackage[left]{lineno} 
\usepackage[colorlinks=true,linkcolor=blue,anchorcolor=blue,urlcolor=blue,citecolor=blue]{hyperref}

\title{Improving an Explicit Algebraic Reynolds Stress Model (EARSM) 
Using Physics Informed Neural Network (PINN) and Neural Network (NN)}
\author{
Lars Davidson \\ 
Div. of  Fluid Dynamics\\
Dept. of  Mechanical Engineering\\
Chalmers University of Technology\\
 SE 412 06 Gothenburg, Sweden \\
Email: lada@chalmers.se
}
\date{}

\begin{document}
\lstset{language=Python,breaklines,
    stepnumber=1,
  basicstyle=\ttfamily,
  columns=fullflexible,
  frame=single,  
  breaklines=true,
  postbreak=\mbox{\textcolor{red}{$\hookrightarrow$}\space},
}

\newcommand{\sbb}{\bar{s}}
\newcommand{\D}{\partial}
\newcommand{\Ob}{{\bar{\Omega}}}
\newcommand{\pb}{\bar{p}}
\newcommand{\vij}{\overline{v'_iv'_j}}
\newcommand{\sbs}{{\bar{s}^*}} 
\newcommand{\sbss}{\bar{s}^{*2}}
\newcommand{\Obs}{{\bar{\Omega}^*}}

\maketitle

\maketitle
\begin{abstract}
Neural Network (NN) is used to improve an Explicit Algebraic Reynolds Stress Model (EARSM).
The under-lying eddy-viscosity model
is the $k-\omega$-PINN-NN model~\cite{davidson-pinn:26} which is an improved
$k-\omega$ model based on  PINN and NN where $k$ and $\omega$ denote turbulent kinetic energy and its specific dissipation.
The NN model for the EARSM in the present study is trained in channel flow
at the friction Reynolds number $Re_\tau = 10\, 000$.  
The Pytorch package in Python is used.
The two input parameters to the NN model
are the total shear stress, $\tau_{tot}$,  and the turbulent viscosity, $\nu_t$,
normalized by the friction velocity, $u_\tau$,  and the distance to the nearest wall.
The Reynolds
stresses computed by the NN model in the CFD code are then 
used in the momentum equations and the production term in the $k$ and
$\omega$ equations.
The new \earsmnn\ model is used for predicting channel flow  at
$Re_\tau = 550, 5\, 200$ and  $10\, 000$ and flat-plate boundary layer
at $2\, 500 \le Re_\theta \le 4\, 500$ as well as the two-dimensional hill. 
The  \earsmnn\  is shown to  give excellent agreement with DNS and experiment, much better than 
the \earsmlowre\  model.
All Python PINN and NN
 scripts as well as the Python CFD code can be downloaded~\citep{davidson-earsm:27}.
\end{abstract}

\section{Introduction}

\label{intro}

 The relation between the strain rate and the Reynolds stresses 
in two-equation eddy-viscosity turbulence models
is usually linear (the Boussinesq assumption).
Non-linear turbulence models were developed in the 1990s, see e.g. \cite{craft:launder:suga:97}.
These non-linear models are based on a subset
of the generalized nonlinear form given by Pope~\cite{pope:75} which is expressed in
ten tensors, $T^n_{ij}$ and  five invariants, i.e.
\begin{eqnarray}
\label{uij-general}
a_{ij} = \sum_{n=1}^{10} G^{(n)}T^n_{ij}, \quad a_{ij} = \uij - \23 k \delta_{ij}
\end{eqnarray}
where $a_{ij}$ is the anisotropy tensor.
Ling \emph{et al.}~\cite{ling_kurzawski_templeton_2016} seem to be the first who 
 used neural networks (NN) and the generalized nonlinear form for predicting the turbulent Reynolds
stress. They use a general non-linear Reynolds stress model in which the stresses are expressed
by Eq.~\ref{uij-general}. 
They trained their neural network using the five invariants as input and the ten tensors as output.
 Six cases were used for training, namely duct flow, channel flow, a jet in cross-flow,
an inclined jet in cross-flow, flow
around a square cylinder and flow through a converging-diverging
channel. 
However, when they include their NN model into their CFD solver,
they apply the NN model only once  and inject the NN stresses and then keep them frozen (sometimes
called the frozen substitution~\cite{fu:22}).

The objective of \cite{PhysRevFluids.3.074602} was also to 
develop a model for the turbulent stress tensor, $\uij$. Contrary to the work 
in \cite{ling_kurzawski_templeton_2016}, they include more influence parameters. They include 
also the gradients of pressure and turbulent kinetic energy, i.e.
\begin{eqnarray*}
b_{ij} = f\left(\vert \sbb\vert, \vert \Ob\vert, \D \pb/\D x_k, \D k/\D x_k\right) 
\end{eqnarray*}
where $\vert\sbb\vert = (\sbb_{ij}\sbb_{ij})^{1/2}$  and $\vert\Ob\vert = (\Ob_{ij}\Ob_{ij})^{1/2}$.
They propose another three influence variables to account for viscous (low-Re number) effects
near walls; they use local Reynolds number, $k^{1/2} y/\nu$ ($y$ denotes wall-distance), turbulent kinetic
energy and the ratio of turbulent to mean flow time scales.
They use a machine learning method based on  random forest regression.

The work in \cite{davidson:24} is the first attempt by the author to improve an EARSM using NN. The main difference
to the present study is that in that work the standard Wilcox $k-\omega$ model was used as the underlying eddy-viscosity
model. Another difference is that a poorer choice is made when selecting input parameters: the non-dimensional
wall distance is used together with the non-dimensional production term in the $k$ equation.  A third
difference is that in  \cite{davidson:24} the model is not applied to any recirculating flow.

Duraisamy \emph{et al.} \cite{ML-review:19} give a  comprehensive review on 
Machine Learning and turbulence modeling. They
survey recent developments in bounding uncertainties in RANS models using physical constraints and  they
present methods how to use 
machine learning
to improve turbulence models. 

Fang \emph{et al.} \cite{fang:20} use a generic MLP model as a simple baseline neural network model.
They use the velocity gradient, $d\vb_1/dx_2$ 
as input and the turbulent shear stress is the  output. They are scaled with the bulk velocity and the wall distance.
Since the model only predicts the turbulent shear and not any other component of the turbulent Reynolds stress
tensor it is only -- as also noted by the authors -- applicable to channel flow.

Weatheritt and Sandberg~\cite{sandberg:JCP:16} employed  Genetic Expression Programming (GEP) to train an EARSM.
They train the model in backward
facing step and periodic hill flow. Then they do \emph{\`a posteriori} simulations of the hill flow.
However, when applying the GPA model they use a  frozen velocity field predicted by a SST $k-\omega$ model.

Akoleka \emph{et al.}~\cite{akoleka:18} use the methodology developed in \cite{sandberg:JCP:16}. They train an EARSM 
using data of a DNS of 
a low-pressure turbine blade. Then they use the EARSM-GEP model to carry out 2D URANS simulations
of the same turbine blade. The under-lying turbulence model is the $k-\overline{v^{\prime 2}}-\omega$ transition model.
However, they use the frozen concept, solving only $\overline{v^{\prime 2}}$ and $\omega$ and taking the remaining variables
from DNS. 

Neural Network (NN) is used in the present work to improve an EARSM. The turbulent kinetic energy 
and its dissipation are predicted  by the \kompinn\ which has been shown to accurately predict the turbulent kinetic 
energy~\cite{davidson-pinn:26}.
The NN model is trained in channel flow
at $Re_\tau = 10\, 000$.  The NN model is stored to disk and subsequently  loaded into the CFD code.
The NN model is called every global iteration in the CFD code to compute the $\beta$ coefficients in the EARSM. Then the Reynolds
stresses are computed which are used in the momentum equations and the production term in the $k$ and 
$\omega$ equation.

The paper is organized as follows. First the equations and the numerical methods are presented in the two following
sections. Next the EARSM models,  the new \earsmnn\ and the \earsmlowre\  models are described. The results
are presented and in the final conclusions are drawn.

\section{Equations and the numerical method for the 2D RANS simulations}

The momentum equations read
\begin{equation}
\label{contRANS} 
\frac{\D \vb_j}{\D x_j} = 0
\end{equation}
\begin{equation}
\label{RANS} 
\frac{\D \vb_j \vb_i}{\D x_j} = \delta_{i1} -\frac{1}{\rho} \frac{\D \pb}{\D x_i} +
\frac{\D}{\D x_j}\left[ \left (\nu +\nu_{eff}\right)\frac{\D \vb_i}{\D x_j}\right] 
- \frac{\D (\vij)_{r} }{\D x_j}
\end{equation}
where $\vb_i$, $\rho$, $p$, $\nu$, $\nu_{t}$ denote velocity vector, density, pressure, kinematic viscosity
and kinematic, turbulent (i.e. modeled)  viscosity, respectively. Index $1$, $2$ and $3$ correspond to $x_1$ (streamwise), 
$x_2$ (wall-normal)  and $x_3$
respectively (i.e. $x$, $y$ and $z$).
The first term on the right-hand side of Eq.~\ref{RANS} 
 is the driving pressure gradient used in fully-developed channel flow; it is not present
in the flat-plate boundary layer. The  effective viscosity, 
$\nu_{eff}$, includes the EARSM coefficient $\beta_1$, see
Eq.~\ref{nu-eff}.
The last term is the divergence of the  residual stress tensor, $(\vij)_{r}$.  The total stress tensor
is 
\begin{equation}
\label{total-stress} 
\vij = - \nu_{eff}\left(\frac{\D \vb_i}{\D x_j}+\frac{\D \vb_j}{\D x_i}\right)+ (\vij)_{r}
\end{equation}

\subsection{The  \kompinn\ model}

\label{kom-DES}

The \kompinn\ model~\cite{davidson-pinn:26} reads
\begin{equation}
\begin{split}
\label{kom}
\frac{\D\left( \vb_j k\right)}{\D x_j}  &=P^k+\frac{\D}{\D
x_j}\left[\left(\nu+\frac{\nu_t}{\sigma_{k,NN}}\right)\frac{\D k}{\D x_j}\right] -C_\mu C_{k,NN} k\omega\\
\frac{\D \left(\vb_j \omega\right)}{\D x_j}   &= C_{\omega_1}\frac{P^k}{\nu_t}
+ \frac{\D}{\D x_j}\left[\left(\nu+\frac{\nu_t}{\sigma_{\omega,NN}}\right)\frac{\D \omega}{\D x_j}\right] 
- C_{\omega 2, NN} \omega^{2} \\
\nu_t=\frac{k}{\omega}
\end{split}
\end{equation}
The production term is computed as 
\begin{equation}
\label{pk-earsm}
P^k = -\vij \frac{\D \vb_i}{\D x_j} 
\end{equation}

In the \kompinn\ there are three new functions compared to the standard Wilcox $k-\omega$ model~\citep{wilcox:88}, 
i.e.  $\sigma_{k,NN}$, $C_{k,NN}$ and $C_{\omega 2, NN}$, see Eq.~\ref{kom}. They are obtained from three NN models,
using the same input parameters, $\tau_{tot}/u_\tau^2$,  and the turbulent viscosity, $\nu_t/(y u_\tau)$, 
as in the new \earsmnn\ model, see Eq.~\ref{tau-tot}.

At the wall-adjacent cells, $\omega$ is not solved but is set as
\begin{eqnarray}
\label{omega_wallbc}
\omega_{w} =  \frac{6\nu}{C_{\omega 2, NN} y^2}
\end{eqnarray}
where $y$ is the wall distance between the wall-adjacent cell center and the wall.
In the standard $k-\omega$ model $ C_{k,NN} = 1$, $\sigma_{k,NN} = \sigma_{k}$,  $\sigma_{\omega,NN}= \sigma_\omega$
and $ C_{\omega 2, NN} =  C_{\omega 2}$.
The coefficients have the values $C_{\omega 1}=5/9$,  $C_{\omega 2}=3/40$,
$\sigma_k=\sigma_\omega=2$ and $C_\mu=0.09$.

It turns out that near the wall, the turbulent Prandtl number, $\sigma_{k,NN}$,
is much smaller than $\sigma_k$. For that reason, also the turbulent Prandtl number
for the $\omega$ equation, $\sigma_\omega$, is modified as
\begin{equation}
\label{prandl_omeba}
\sigma_{\omega,NN} = \min\left(2\sigma_{k,NN},\sigma_\omega\right)
\end{equation}

The \pycalcr\ code is used~\citep{pycalc-rans-url} for solving the discretized equations.
It is  an incompressible, finite volume code written in Python. It is fully vectorized
(i.e. no for loops).
The convective terms in the momentum equations are discretized using the MUSCL scheme~\citep{vanleer:79}
(a second-order bounded upwind scheme) and the hybrid $1^{st}$ order upwind/$2^{nd}$ order central scheme is used for
$k$ and $\omega$ equations.
The numerical procedure is based on the pressure-correction method, 
SIMPLEC,  and a collocated grid arrangement using Rhie-Chow interpolation~\citep{rhie:chow}.

\section{Equations and the numerical method for the hill-flow simulations}

The unsteady momentum equations for the periodic hill flow read
\begin{equation}
 \label{mom1} 
\frac{\D\vb_i}{\D t} + \frac{\D\left( \vb_j \vb_i\right)}{\D x_j} = \a \delta_{1i}
- \frac{1}{\rho} \frac{\partial \bar{p}}{\D x_i}  +
\frac{\D}{\D x_j}\left[ \left (\nu +\nu_{eff}\right)\frac{\D \vb_i}{\D x_j}\right] 
- \frac{\D (\vij)_{r} }{\D x_j}
 \end{equation}
where the term $\a \delta_{1i}$ is the driving pressure gradient in the streamwise direction.
The coefficient $\a$ is given in Eq.~\ref{alpha}.

The finite volume code \pycalc~\citep{pyCALC-LES} is used. It is written in Python and is
fully vectorized (i.e. no \texttt{for} loops).
 The solution procedure is based on fractional step. The second-order  MUSCL scheme~\citep{vanleer:79}
is used for the convective terms in the $\vb_i$ equations.
The $k$ and $\omega$ equations are given in Eq.~\ref{kom} (adding the unsteady term $\D /\D t$) using the same
discretization.

The only reason why \pycalcr\ is not used for this flow is that the author did not succeed in adjusting the $\a$
coefficient, in a reasonable manner, see Eq.~\ref{alpha}. The discretization in space in \pycalc\ is identical to that
in \pycalcr. The main difference is how the pressure-velocity coupling  is treated; furthermore  the latter code was
developed for unsteady,  three-dimensional flow  whereas the former is used for two-dimensional flow.

Above, we have used tensor notation for the velocity vector ($\bar{v}_1, \bar{v}_2, \bar{v}_3$) and for the
space vector ($x_1, x_2, x_3$). Below, we will often replace them
with  $\bar{u}, \bar{v}, \bar{w}$ and  $x, y, z$.

\section{The EARSM}

The Algebraic Stress Model (ASM)~\cite{rodi:76} with the LRR pressure-strain model~\cite{lrr:75}  
reads~\cite{davidson:MoF-url}
\begin{equation}
\label{ams-lrr-appendix}
\begin{split}
\left(c_1 -1 +P^k/\e\right) a_{ij} &= -\frac{8}{15}
\sbb_{ij}  + \frac{7c_2 +1}{11} (a_{ik} \Ob_{kj} - \Ob_{ik} a_{kj} ) \\
&- \frac{5 - 9c_2}{11}\left(a_{ik}\sbb_{kj} + \sbb_{ik}a_{kj} -\frac{2}{3} a_{mn}\sbb_{nm} \delta_{ij}\right) \\
\sbb_{ij} &= \12\left(\frac{\D \vb_i}{\D x_j}+\frac{\D \vb_j}{\D x_i}\right), \quad 
\Ob_{ij} = \12\left(\frac{\D \vb_i}{\D x_j}-\frac{\D \vb_j}{\D x_i}\right)
\end{split}
\end{equation}
where $a_{ij}$ is the anisotropy tensor
\begin{equation}
\label{aij}
a_{ij} = \frac{\vij}{k} -\23\delta_{ij}
\end{equation}
Girimaji~\cite{girimaji:96a,girimaji:ICASE}  and Wallin \& Johansson~\cite{wallin:johansson:00,wallin:johansson:96} show
how Eq.~\ref{ams-lrr-appendix} can be formulated as an \emph{explicit} equation for $a_{ij}$ as 
\begin{equation}
\label{asm-general-appendix}
 a_{ij}  = \beta_1 \sbs_{ij}  + 
\beta_2\left(\sbs_{ik}\sbs_{kj} -\frac{1}{3} \sbs_{mn}\sbs_{nm} \delta_{ij}\right) +
\beta_4(\sbs_{ik}\Obs_{kj}- \Obs_{ik}\sbs_{kj})
\end{equation}
It is shown in Appendix~\ref{appendix:EARSM} (and the publications cited therein) how to solve this equation. 
In Appendix~\ref{appendix:EARSM}
we also show that the $\beta_2$ term in Eq.~\ref{asm-general-appendix} vanishes both in the momentum equation 
and the production term (but it does improve the prediction of the normal Reynolds stresses). 
The contribution of the $\beta_4$ term is also zero in the production term. Finally we explain
why the quadratic term (the $\beta_2$ term) in Eq.~\ref{asm-general-appendix} is retained although it should 
be omitted according to the Cayley-Hamilton theorem.

The Reynolds stress tensor including only the first term in 
Eq.~\ref{asm-general-appendix} corresponds to the usual Boussinesq assumption with $C_\mu = -0.5 \beta_1$
\begin{equation}
\label{bouss}
\left(\vij\right)_{Bouss}  =   \beta_1 k \sbs_{ij} + \23 k \delta_{ij}  =   \beta_1 k T \sbb_{ij} + \23 k \delta_{ij}  =
 -2\nu_{eff} \sbb_{ij} + \23 k \delta_{ij} 
\end{equation}
where $T = \left( C_\mu \omega\right)^{-1}$ in the fully turbulent region (see Eq.~\ref{earsm0}) and
\begin{equation}
\label{nu-eff}
\nu_{eff} = -0.5\beta_1 k T
\end{equation}
%
is the effective viscosity.
The discretized momentum equation on 
matrix form reads
\begin{equation}
\label{matrix-eq}
A W = b
\end{equation}
where $W$ is $\vb_1$ or $\vb_2$. The term including the effective viscosity, $\nu_{eff}$, in Eq.~\ref{bouss} 
is included in $A$ which greatly improves the numerical stability of the CFD code.

\subsection{The Neural Network model}

\label{sec:NN-model}

Instead of computing $\beta_1$,  $\beta_2$ and   $\beta_4$ from Eqs.~\ref{beta1-4-earsm} and
\ref{earms-analyt},  we will in the present work 
make them functions of two input parameters using Neural Network (NN).
 The Pytorch package in Python is used.

In fully-developed channel flow the EARSM (Eq.~\ref{asm-general-appendix}) reads:
\begin{equation}
\label{uij-channel}
\begin{split}
a_{11}  &= \frac{1}{12}  \dudysq (\beta_2 - 6 \beta_4), \quad
a_{22}  =  \frac{1}{12} \dudysq (\beta_2 +6\beta_4)\\
 a_{12}   &=  \frac{\beta_1}{2} \dudys, \quad \dudys  = T  \dudy, \quad a_{33} = -a_{11} - a_{22}
\end{split}
\end{equation}
The spanwise normal anisotropy, $a_{33}$, is defined by $a_{ii} = 0$.
From the relations above, we get the targets for the NN model
\begin{equation}
\label{beta-DNS}
\beta_1 = \frac{2a_{12}}{\dudys}, \quad   \beta_2 = \frac{6(a_{11} + a_{22})}{  \dudysq }, \quad 
\beta_4 = \frac{a_{22} - a_{11} }{ \dudysq }
\end{equation}
%
where the Reynolds stresses are DNS data of channel flow 
whereas $\dudy$, $k$ and $\omega$  are taken from a 
pre-cursor \kompinn\ simulation. The reason why the three latter parameters are taken from 
a pre-cursor \kompinn\ simulation  rather than from DNS is that they are used as part of input parameters in the CFD code
when using the NN model for predicting $\beta_1$,  $\beta_2$ and   $\beta_1$ and are therefore more suitable. 
Furthermore, in order to get correct normal stresses, it is imperative
that the under-lying eddy-viscosity model predicts an accurate turbulent kinetic energy. There are few other (if any) 
 turbulence models in the literature that succeeds in doing that except the \kompinn\ model.



\begin{table}
\begin{center}
\begin{tabular}{|c|c|c|c|c|c|c|}\hline
     & $\tau_{tot}/u_\tau^2$          &$\nu_t/(y u_\tau)$    & $\beta_1$   & $\beta_2$  & $\beta_4$ \\ \hline
min  & $0.091$                        & $1.9 \cdot 10^{-4}$ & $-0.18$     & $0.18$      & $-0.64$ \\  \hline
max  & $0.995$                        & $0.38$              & $-0.0084$   & $0.84$      &  $-0.083$ \\  \hline
\end{tabular}
\end{center}
\caption{NN model. Minimum and maximum values for the input parameters and the $\beta$ coefficients.}
\label{min-max}
\end{table}

The process for creating and using the NN model can be described  as follows.

\begin{enumerate}
\item Select the same two input parameters as in the \kompinn\ model~\cite{davidson-pinn:26}, i.e.  
$\tau_{tot}/u_\tau^2$ and $\nu_t/(y u_\tau)$. The total stress, $\tau_{tot}$,  reads
\begin{equation}
\label{tau-tot}
\tau_{tot} = 2\left(\nu+\nu_t \right)  \left(\sbb_{ij}   \sbb_{ij}\right)^{1/2}
\end{equation}
\item The output (target) parameters are $\beta_1$,  $\beta_2$,  $\beta_4$.
\item Train the NN model in fully-developed channel flow at $Re_\tau = 10\, 000$.
\item Load the NN model into the CFD code to compute  $\beta_1$,  $\beta_2$,  $\beta_4$ in the EARSM. 
\item Validate the  NN model by applying the  CFD code to other flows.
\end{enumerate}
This new turbulence model is called the \earsmnn\ model.
The Python code for the NN model is found in Appendix~\ref{appendix-NN-model} (Listing~\ref{EARSM-PINN_NN}).
It should be noted that when the NN model is used in the CFD code, the input and output parameters are not
allowed to exceed the min/max during training. That is why the min/max values are stored to disk at
the end of Listing~\ref{EARSM-PINN_NN}. The min/max values are given in Table~\ref{min-max}.

In the Results section it is found that in the hill flow simulations oscillations
appear in the residual stresses (see Eq.~\ref{mom1}). These oscillations are filtered-out with a Gaussian one-dimensional
filter, see Appendix~\ref{sec:gauss-filter}.

All Python PINN and NN
 scripts as well as the Python CFD code can be downloaded~\citep{davidson-earsm:27}. 

\subsection{Simplified EARSM}

We will benchmark the \earsmnn\ model with a simplified EARSM~\cite{menter:12} which in this work was found
to be superior to the standard EARSM (not shown).
The \kompinn\ is used as the underlying eddy-viscosity model also for the simplified EARSM.
In this simplified EARSM 
the equilibrium assumption is used~\cite{menter:12}
\begin{equation}
\label{pk-equib}
\frac{P^k}{\e} = \left( 2C_\mu II_S\right)^{1/2}.
\end{equation}
Instead of using Eq.~\ref{earsm19},  $N$ is simply taken from Eq.~\ref{A1-A4} with $A_3 = 1.8$ and
 $A_4=2.25$. 
Finally, a low-Re number correction is added, see Appendix~\ref{sec_low-re}.

\begin{figure}
\captionsetup[subfigure]{aboveskip=-2pt,belowskip=-2pt}
\centering
\begin{subfigure}[t]{0.5\textwidth}
\centering
\includegraphics[scale=0.3,clip=]{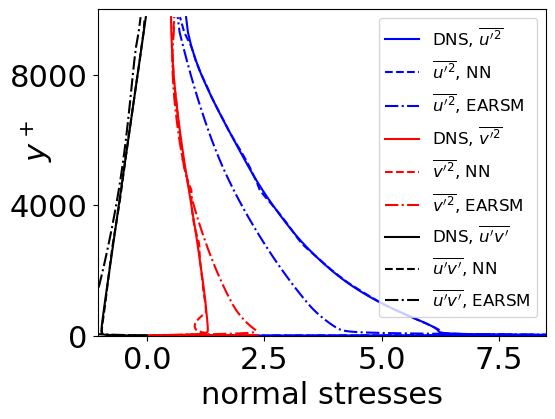}
\caption{Reynolds stresses.}
\label{NN-10000-uu-vv-ww}
\end{subfigure}%
\begin{subfigure}[t]{0.5\textwidth}
\centering
\includegraphics[scale=0.3,clip=]{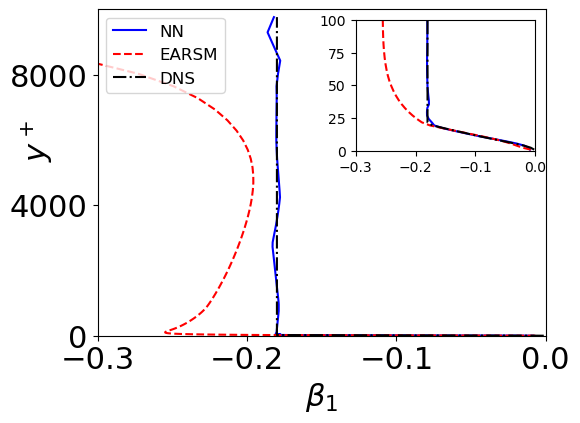}
\caption{$\beta_1$ coefficient}
\label{beta1}
\end{subfigure}
\begin{subfigure}[t]{0.5\textwidth}
\centering
\includegraphics[scale=0.3,clip=]{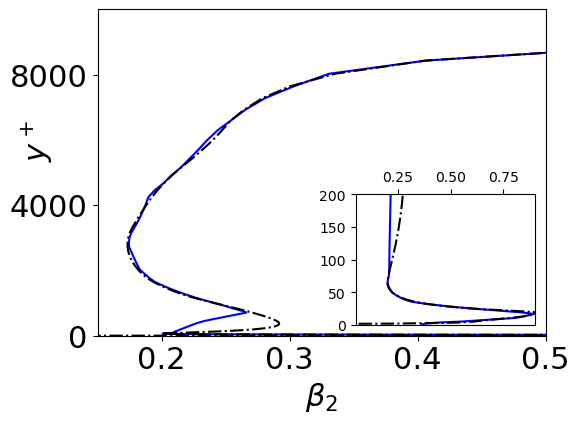}
\caption{$\beta_2$ coefficient}
\label{beta2}
\end{subfigure}%
\begin{subfigure}[t]{0.5\textwidth}
\centering
\includegraphics[scale=0.3,clip=]{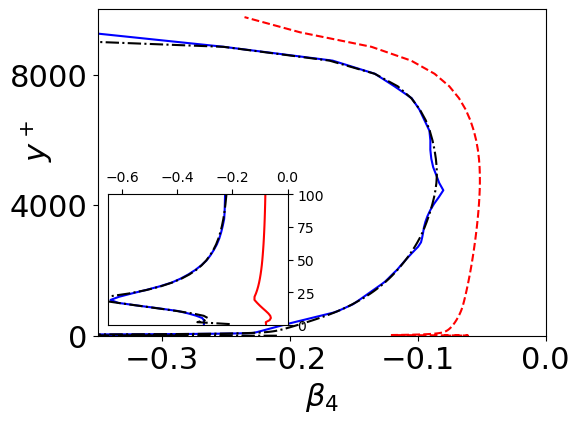}
\caption{$\beta_4$ coefficient}
\label{beta4}
\end{subfigure}%
\caption{Computed with the \earsmnn\ and \earsmlowre\ models (no CFD). $Re_\tau = 10\, 000$. Markers: DNS data~\cite{hoyas:10000}}
\label{NN-10000}
\end{figure}

\subsection{Results of the NN model (no CFD)}

Figure~\ref{NN-10000} shows the predicted stresses and $\beta$ coefficients by the NN model for channel flow at $Re_\tau = 10\, 000$.. 
The predictions by the low-Re EARSM are also included. 
Since the NN model was trained on the same
flow, the agreement with DNS is excellent. The predictions by the low-Re EARSM is much worse.
However, the important comparison will be presented in the following Result section where both 
EARSM models will be included in the CFD code.

As can be seen in Fig.~\ref{beta1}, DNS and the NN model give a $\beta_1$ coefficient that
is almost constant in the larger part of the channel.
The reason is that for  $x_2^+ \gtrsim 25$, $T=1/(C_\mu \omega)$ (see Eq.~\ref{earsm0}) and then $\beta_1$ is the ratio of the 
DNS shear stress to the $k-\omega$ shear stress multiplied by a constant, i.e. 
\begin{equation*}
\beta_1 = \frac{2a_{12}}{\dudys} = \frac{2\left(\uv\right)_{DNS}}{\left(k T \dudy\right)_{k-\omega}} = -2C_\mu
\end{equation*}
Near the wall ($x_2^+ \lesssim 25$), $T = 6\left(\frac{\nu}{C_\mu k \omega}\right)^{1/2}$, see Eq.~\ref{earsm0}, $\beta_2$ 
 goes to zero as $y^+ \rightarrow 0$, see Fig.~\ref{beta1}.

The $\beta_2$ coefficient (Eq.~\ref{beta-DNS})  has a peak at $y^+ \simeq 25$, see Fig.~\ref{beta2}. It is because 
$\left(\dudys\right)^{-1} \equiv  \left(\tau \dudy\right)^{-1}$ has a peak at the same location.

\section{Results}

\label{results}

\begin{figure}
\captionsetup[subfigure]{aboveskip=-2pt,belowskip=-2pt}
\centering
\begin{subfigure}[t]{0.5\textwidth}
\centering
\includegraphics[scale=0.3,clip=]{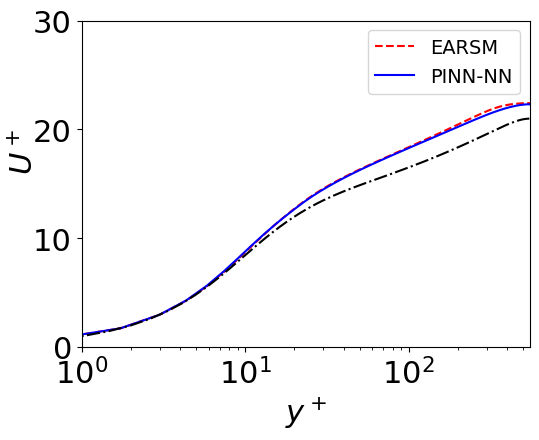}
\caption{Velocity.}
\label{u-550}
\end{subfigure}%
\begin{subfigure}[t]{0.5\textwidth}
\centering
\includegraphics[scale=0.3,clip=]{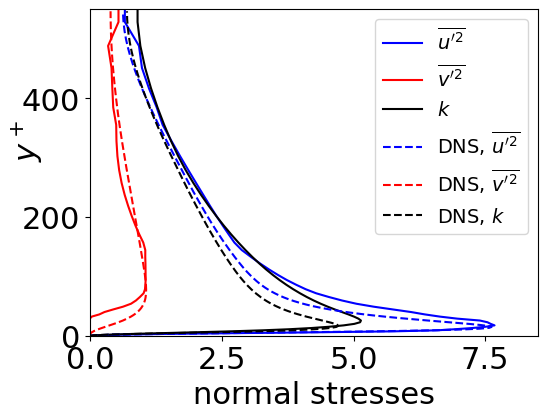}
\caption{\earsmnn.}
\label{stress-nn-550}
\end{subfigure}
\begin{subfigure}[t]{0.5\textwidth}
\centering
\includegraphics[scale=0.3,clip=]{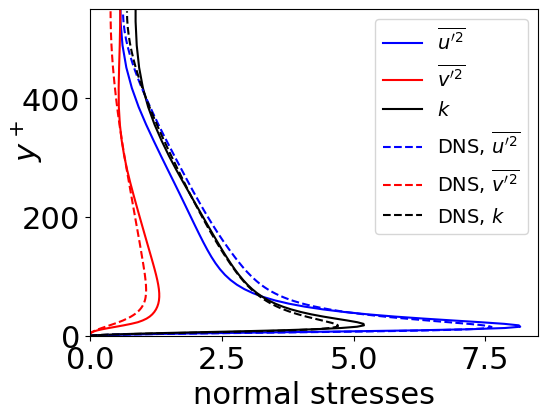}
\caption{low-Re EARSM.}
\label{stress-earsm-550}
\end{subfigure}%
\begin{subfigure}[t]{0.5\textwidth}
\centering
\includegraphics[scale=0.3,clip=]{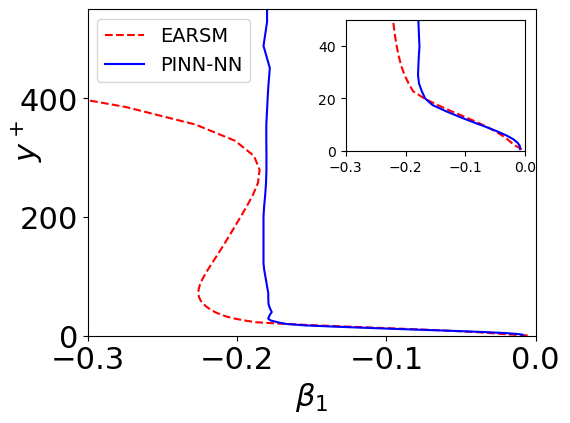}
\caption{$\beta_1$ coefficient.}
\label{beta1-550}
\end{subfigure}
\begin{subfigure}[t]{0.5\textwidth}
\centering
\includegraphics[scale=0.3,clip=]{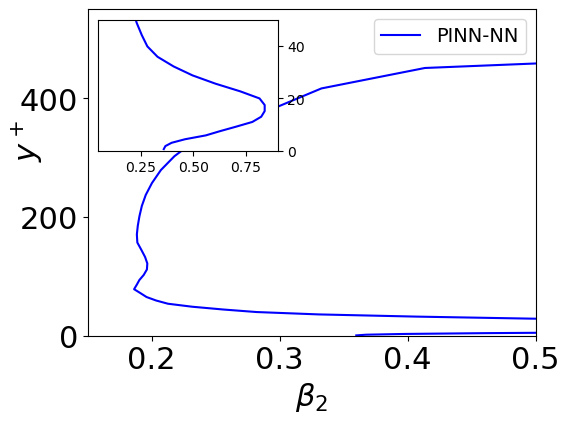}
\caption{$\beta_2$ coefficient.}
\label{beta2-550}
\end{subfigure}%
\begin{subfigure}[t]{0.5\textwidth}
\centering
\includegraphics[scale=0.3,clip=]{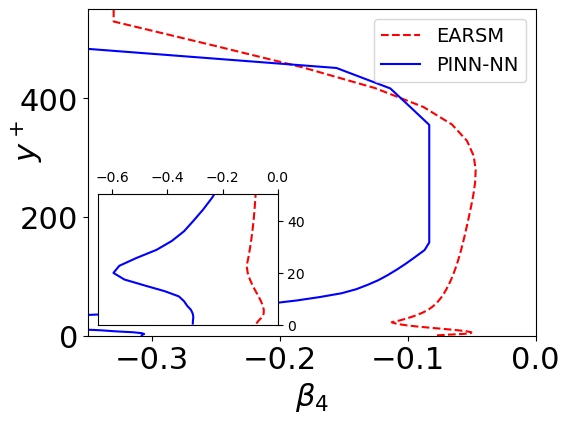}
\caption{$\beta_4$ coefficient.}
\label{beta4-550}
\end{subfigure}%
\caption{Channel flow. $Re_\tau = 550$. Markers: DNS data~\cite{hoyas:jimenez:08}}
\label{channel-550}
\end{figure}

\begin{figure}
\captionsetup[subfigure]{aboveskip=-2pt,belowskip=-2pt}
\centering
\begin{subfigure}[t]{0.5\textwidth}
\centering
\includegraphics[scale=0.3,clip=]{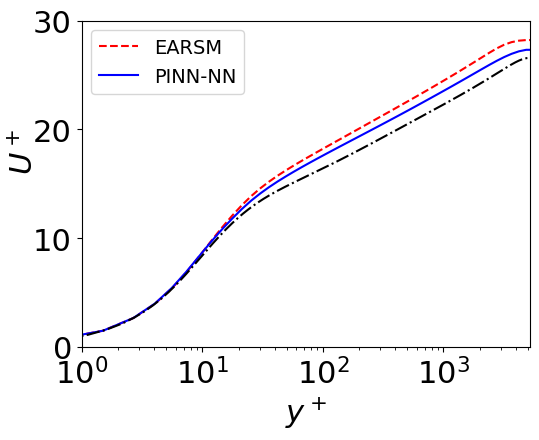}
\caption{Velocity.}
\label{u-5200}
\end{subfigure}%
\begin{subfigure}[t]{0.5\textwidth}
\centering
\includegraphics[scale=0.3,clip=]{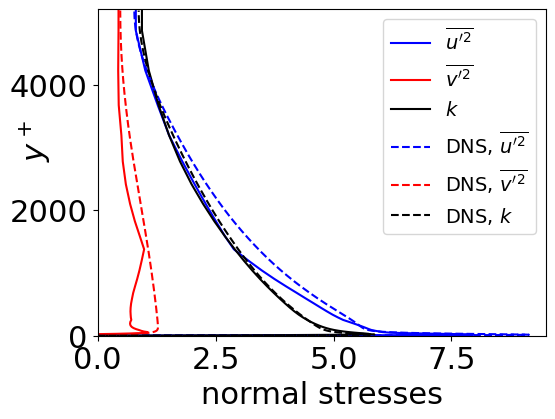}
\caption{\earsmnn.}
\label{stress-nn-5200}
\end{subfigure}
\begin{subfigure}[t]{0.5\textwidth}
\centering
\includegraphics[scale=0.3,clip=]{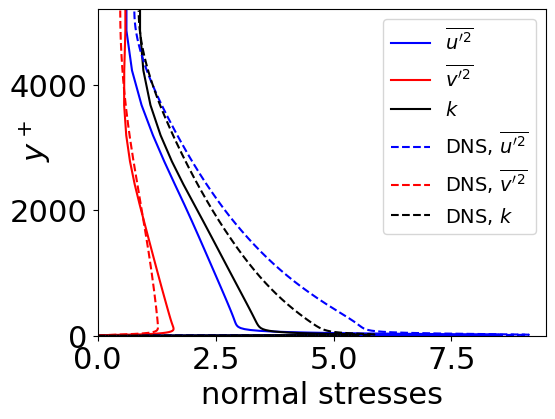}
\caption{low-Re EARSM.}
\label{stress-earsm-5200}
\end{subfigure}%
\begin{subfigure}[t]{0.5\textwidth}
\centering
\includegraphics[scale=0.3,clip=]{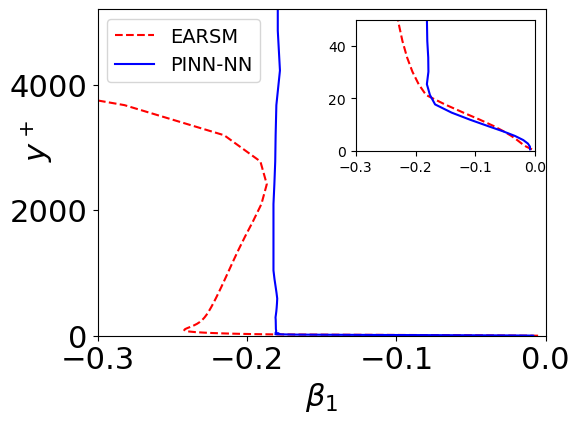}
\caption{$\beta_1$ coefficient.}
\label{beta1-5200}
\end{subfigure}
\begin{subfigure}[t]{0.5\textwidth}
\centering
\includegraphics[scale=0.3,clip=]{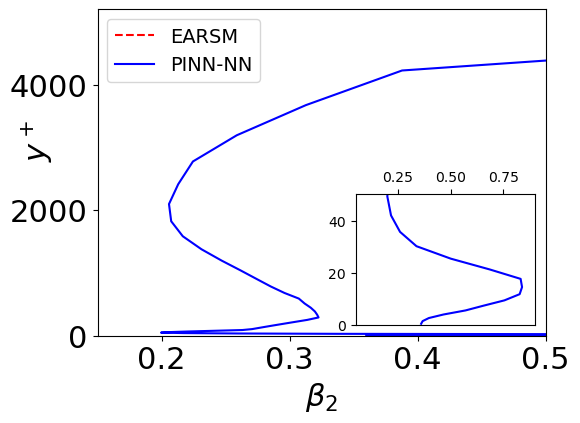}
\caption{$\beta_2$ coefficient.}
\label{beta2-5200}
\end{subfigure}%
\begin{subfigure}[t]{0.5\textwidth}
\centering
\includegraphics[scale=0.3,clip=]{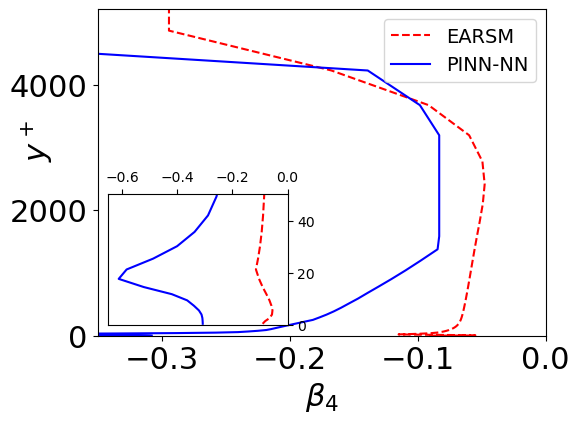}
\caption{$\beta_4$ coefficient.}
\label{beta4-5200}
\end{subfigure}%
\caption{Channel flow. $Re_\tau = 5\, 200$. Markers: DNS data~\citep{moser:15}}
\label{channel-5200}
\end{figure}

\begin{figure}
\captionsetup[subfigure]{aboveskip=-2pt,belowskip=-2pt}
\centering
\begin{subfigure}[t]{0.5\textwidth}
\centering
\includegraphics[scale=0.3,clip=]{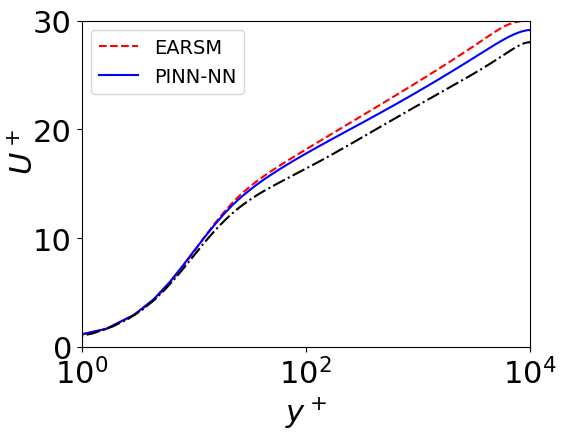}
\caption{Velocity.}
\label{u-10000}
\end{subfigure}%
\begin{subfigure}[t]{0.5\textwidth}
\centering
\includegraphics[scale=0.3,clip=]{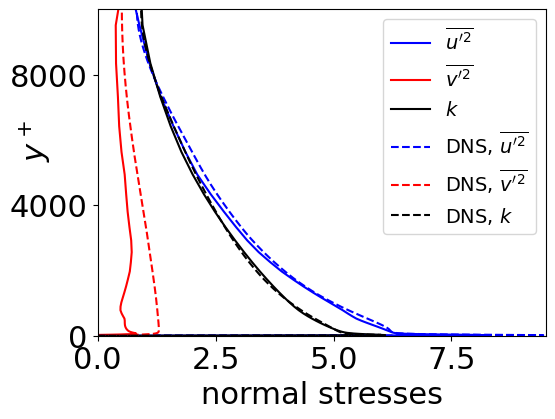}
\caption{\earsmnn.}
\label{stress-nn-10000}
\end{subfigure}
\begin{subfigure}[t]{0.5\textwidth}
\centering
\includegraphics[scale=0.3,clip=]{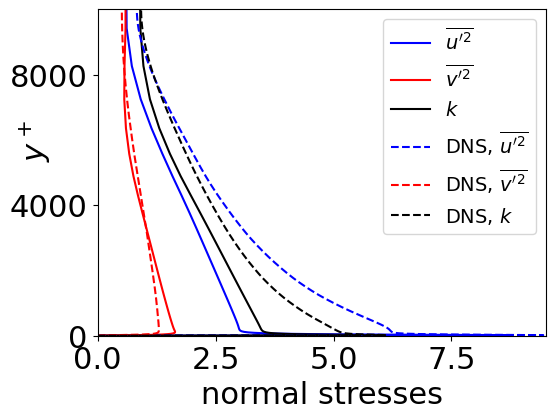}
\caption{low-Re EARSM.}
\label{stress-earsm-10000}
\end{subfigure}%
\begin{subfigure}[t]{0.5\textwidth}
\centering
\includegraphics[scale=0.3,clip=]{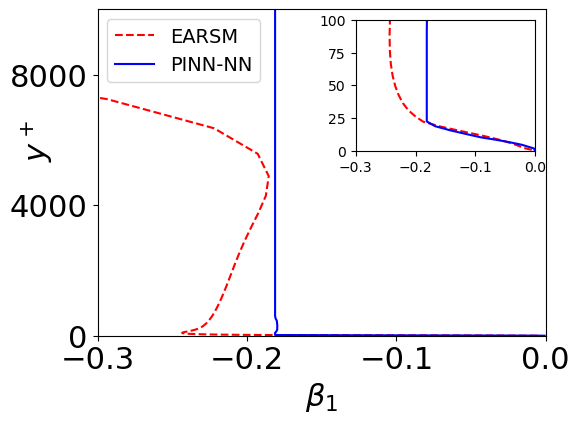}
\caption{$\beta_1$ coefficient.}
\label{beta1-10000}
\end{subfigure}
\begin{subfigure}[t]{0.5\textwidth}
\centering
\includegraphics[scale=0.3,clip=]{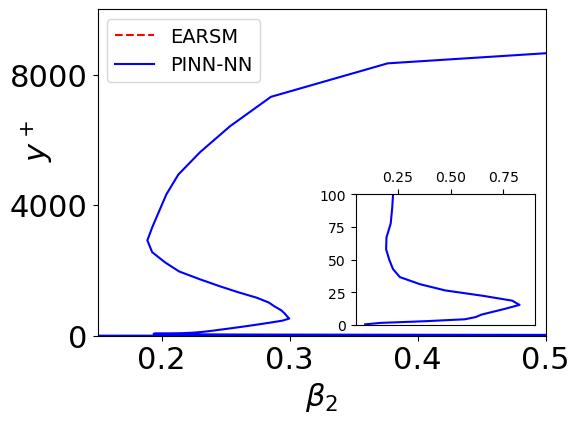}
\caption{$\beta_2$ coefficient.}
\label{beta2-10000}
\end{subfigure}%
\begin{subfigure}[t]{0.5\textwidth}
\centering
\includegraphics[scale=0.3,clip=]{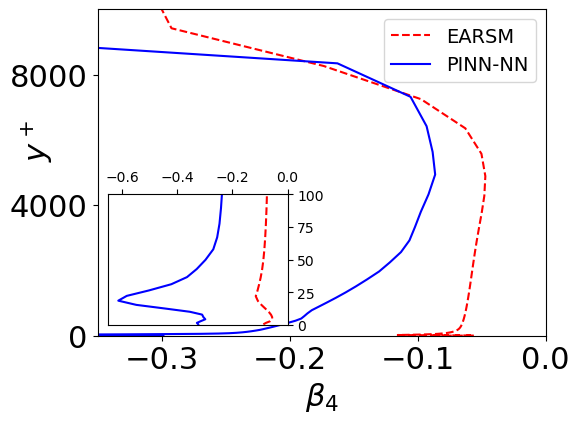}
\caption{$\beta_4$ coefficient.}
\label{beta4-10000}
\end{subfigure}%
\caption{Channel flow. $Re_\tau = 10\, 000$. Markers: DNS data~\cite{hoyas:10000}.}
\label{channel-10000}
\end{figure}

A NN model for the $\beta_1$, $\beta_2$ and $\beta_4$ was 
developed in the previous section.
The $\beta$ coefficients are then used in Eq.~\ref{asm-general-appendix} for computing the anisotropy tensor, $a_{ij}$.
The underlying eddy-viscosity model is the \kompinn\ model 
which includes another three NN models: the turbulent Prandtl number, $\sigma_{k,NN}$,  and
the coefficients, $C_{k,NN}$ and
 $C_{\omega 2,NN}$, see Eq.~\ref{kom}.
 The new EARSM is called the \earsmnn\ model which hence in total  includes four NN models. 
They use the same input parameters,
 $\tau_{tot}/u_\tau^2$ and $\nu_t/(y u_\tau)$.

The NN models are incorporated in the CFD code \pycalcr\ as follows (the procedure is identical in \pycalc).

\begin{enumerate}
\item At the first iteration, load the NN models into \pycalcr\
\item Solve the $\vb_1$ and  $\vb_2$ equations (Eq.~\ref{RANS}) and the continuity equation (Eq.~\ref{contRANS},
 i.e. the pressure correction equation).
\item Call the EARSM NN model to compute  $\beta_1$,  $\beta_2$ and  $\beta_1$ and then the anisotropic 
stresses (Eq.~\ref{asm-general-appendix}). 
\item Compute the turbulent  Reynolds stresses (and the effective turbulent viscosity, Eq.~\ref{nu-eff}) which are used in the
$\vb_1$ and  $\vb_2$ equations (Eq.~\ref{RANS})
and the production term, $P^k$ (Eq.~\ref{pk-earsm}).
\item Call three NN models to compute $\sigma_{k,NN}$, $C_{k,NN}$ and $C_{\omega 2,NN}$ which are used in the $k$ and $\omega$
equations (Eq.~\ref{kom}).
\item Solve $k$ and $\omega$  equations. 
\item Compute $\nu_t = k/\omega$ which is used in the turbulent diffusion terms of $k$ and $\omega$.
\item End of global iteration. Repeat from Step 2 until convergence (1000s of iterations)
\end{enumerate}

The new model is validated in three types of flows: fully-developed channel flow
 ($Re_\tau = 550$, $5\, 200$ and  $Re_\tau = 10\, 000$), flat-plate boundary layer flow and flow over a hill.
The boundary conditions at the walls are  $\bar{u} = \bar{v}  = k=0$; $\omega$ is at the center of the wall-adjacent cells
fixed according to Eq.~\ref{omega_wallbc}.

\begin{table}
\begin{center}
\begin{tabular}{|c|c|c|c|c|c|}\hline
$Re_\tau$ & $N_y$ & $s_y$ & $ y^+$ \\ \hline
$ 550$  & $96$ & $1.08$ & $ 0.56$ \\ \hline
$5\, 200$ & $96$ & $1.15$ & $0.48$ \\ \hline
$10\, 000$   &  $110$  & $1.14$   & $0.5$  \\ \hline
\end{tabular}
\end{center}
\caption{Channel flow. Reynolds number ($Re_\tau$), number of cells in the wall-normal direction ($N_y$),
grid stretching ($s_y$) and location of wall-adjacent cell center ($ y^+$).}
\label{tabell-channel}
\end{table}

\subsection{Fully-developed channel flow.}

\label{sec:channel}

Fully-developed, i.e. one-dimensional,  channel flows are simulated
using \pycalcr. The $\bar{u}$, $k$ and $\omega$ equations are solved.
The flow is driven by a prescribed pressure gradient (the first term on the right-hand side of Eq.~\ref{RANS}).
All quantities are made non-dimensional with half-channel width, $\delta$,  and friction velocity, $u_\tau$.
The lower low is located at $y=0$ and the upper wall at $y=2$.
Quantities with superscript
$+$ are made non-dimensional with kinematic viscosity, $\nu$, and  $u_\tau$. The details of the grids are shown in 
Table~\ref{tabell-channel}.

Figures~\ref{channel-550}, \ref{channel-5200} and  \ref{channel-10000} present the velocity profiles, normal turbulent Reynolds
stresses, the turbulent kinetic energy  and the three $\beta$ coefficients predicted with the \earsmnn\ and the low-Re 
EARSM models for the three Reynolds numbers. The velocity profiles are somewhat over-predicted at all Reynolds
numbers. The normal stresses and the turbulent kinetic energy are slightly better predicted with 
the low-Re EARSM model at $Re_\tau = 550$ but for the other two Reynolds
numbers they are much better predicted with the \earsmnn\ model.
The three $\beta$ coefficients are at all Reynolds numbers 
fairly similar to those computed with no CFD (Fig.~\ref{NN-10000})

The $\beta_1$ coefficient -- as all $\beta$ coefficients
and input parameters -- are limited to the min/max found when training the NN model (see Table ~\ref{min-max}).
The $\beta_1$ coefficient  is limited at its minimum value
in a large part of the channel
(Figs.~\ref{beta1-550}, \ref{beta1-5200} and  \ref{beta1-10000}). 

\begin{figure}
\captionsetup[subfigure]{aboveskip=-2pt,belowskip=-2pt}
\centering
\begin{subfigure}[t]{0.5\textwidth}
\centering
\includegraphics[scale=0.3,clip=]{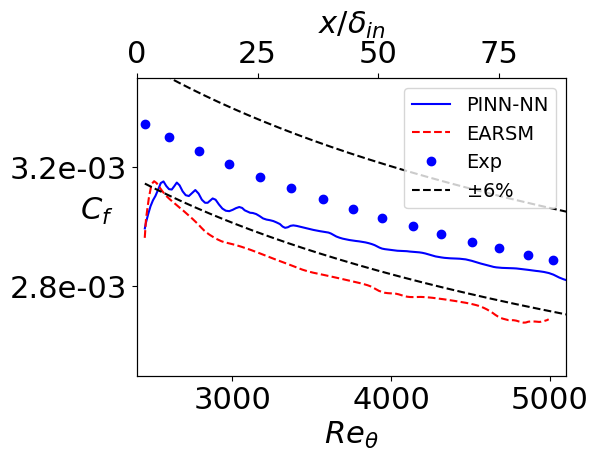}
\caption{\earsmnn.}
\label{cf-bound}
\end{subfigure}%
\begin{subfigure}[t]{0.5\textwidth}
\centering
\includegraphics[scale=0.3,clip=]{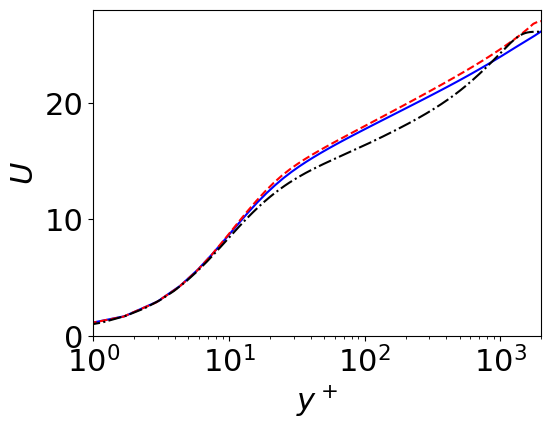}
\caption{Velocity.}
\label{u-bound}
\end{subfigure}
\begin{subfigure}[t]{0.5\textwidth}
\centering
\includegraphics[scale=0.3,clip=]{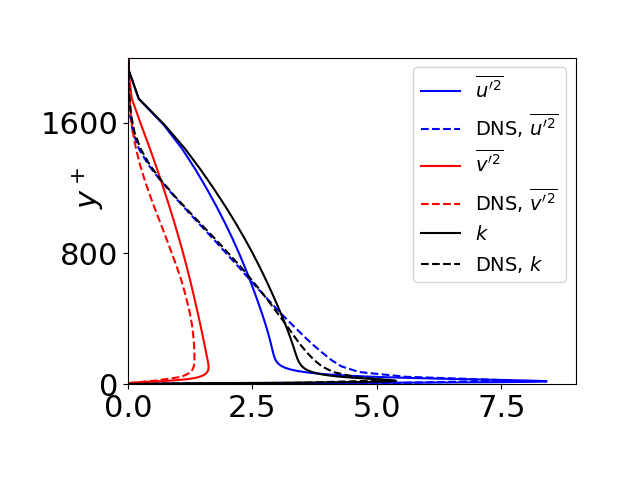}
\caption{low-Re EARSM.}
\label{stress-earsm-bound}
\end{subfigure}%
\begin{subfigure}[t]{0.5\textwidth}
\centering
\includegraphics[scale=0.3,clip=]{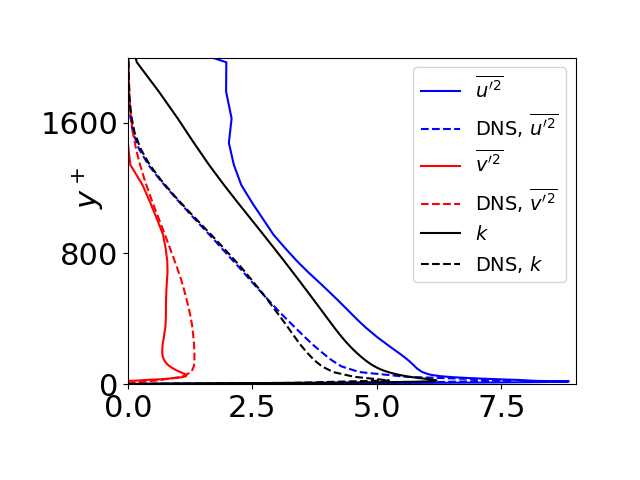}
\caption{\earsmnn.}
\label{stress-pinn-bound}
\end{subfigure}
\begin{subfigure}[t]{0.5\textwidth}
\centering
\includegraphics[scale=0.3,clip=]{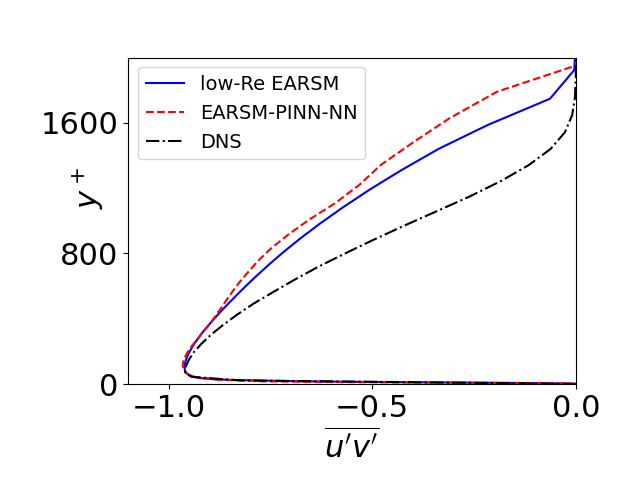}
\caption{Turbulent shear stress.}
\label{uv-bound}
\end{subfigure}%
\begin{subfigure}[t]{0.5\textwidth}
\centering
\includegraphics[scale=0.3,clip=]{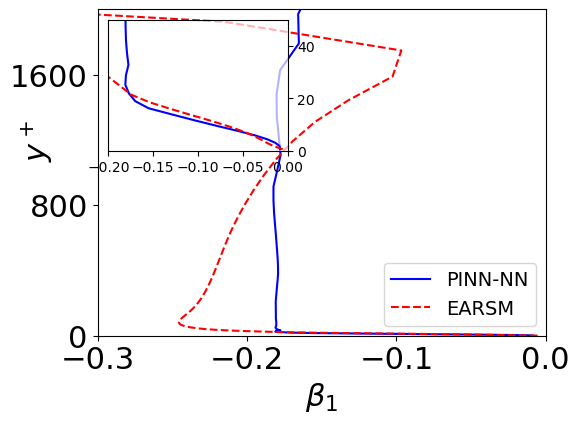}
\caption{$\beta_1$ coefficient.}
\label{beta1-bound}
\end{subfigure}
\begin{subfigure}[t]{0.5\textwidth}
\centering
\includegraphics[scale=0.3,clip=]{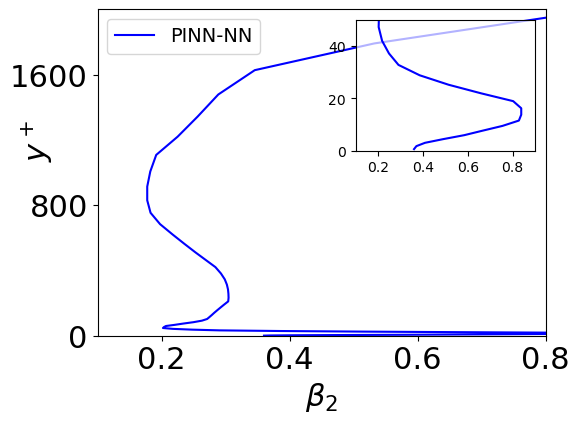}
\caption{$\beta_2$ coefficient.}
\label{beta2-bound}
\end{subfigure}%
\begin{subfigure}[t]{0.5\textwidth}
\centering
\includegraphics[scale=0.3,clip=]{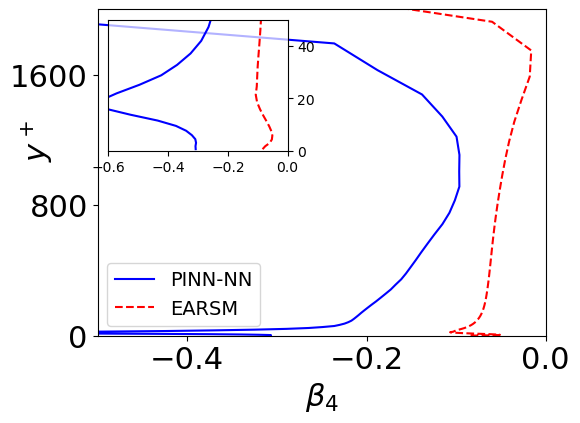}
\caption{$\beta_4$ coefficient.}
\label{beta4-bound}
\end{subfigure}%
\caption{Flat-plate boundary layer. Profiles at $Re_\theta = 4\, 500$. DNS~\citep{sillero:13}.}
\label{bound}
\end{figure}

\subsection{Flat-plat boundary layer flow.}

This flow is also  simulated using \pycalcr.
The Reynolds number at the inlet is $Re_{\theta}=2\, 550$.
The mean inlet profiles are taken
from a pre-cursor 2D RANS simulation.
The grid has $150 \times 90$ cells ($x$, $y$).
The domain size is
$92 \delta_{in} \times 20 \delta_{in}$ where $\delta_{in}$ denotes the boundary-layer thickness at the inlet.
The grid is stretched in the wall-normal direction by $10\%$ up to $y=6.7\delta_{in}$  
where the cell size is $\Delta_y  =   0.6\delta_{in}$. It is kept constant for $ y > 6.7\delta_{in}$. The  grid
is stretched by $1\%$ in the streamwise direction. The non-dimensional wall distance for the wall-adjacent
cell at $Re_\theta =4\, 500$ is
 $y^+ = 0.54$.

Figure~\ref{bound} shows 
the skin friction, velocity profile, the turbulent stresses, the turbulent kinetic energy and the $\beta$ coefficients
for the two EARSM models. The \earsmnn\ model predicts a better skin friction 
than the \earsmlowre\ model
(which is the most important parameter).
The peaks of the streamwise stress and the turbulent kinetic energy are  actually
 better predicted by the low-Re EARSM but the form of the profiles are better predicted by the \earsmnn\ model.
The velocity profiles and shear stresses predicted by the two models are very similar.

The $\beta$ coefficients are a bit different compared to Fig.~\ref{NN-10000} and to the channel flows
(Figs.~\ref{beta1-550}, \ref{beta1-5200} and  \ref{beta1-10000}). The \earsmlowre\ model predicts 
a local 
peak in $\beta_1$ in the outer region at $y^+ \simeq 1600$. 
That reflects a local peak in $T \D \vb_1/\D x_2$ (which is the dominant gradient
in $II_S$ in Eq.~\ref{pk-equib}) because near the outer
edge of the boundary layer $T$ increases faster than $\D \vb_1/\D x_2$ decreases. This peak is in the \earsmnn\ model prevented
because both input parameters at this location (and further away from the wall) are limited by their minimum values, 
$\tau_{tot}/u_\tau^2 = 0.091$ and $\nu_t/(y u_\tau) = 1.9\cdot 10^{-4}$, see Table~\ref{min-max}.

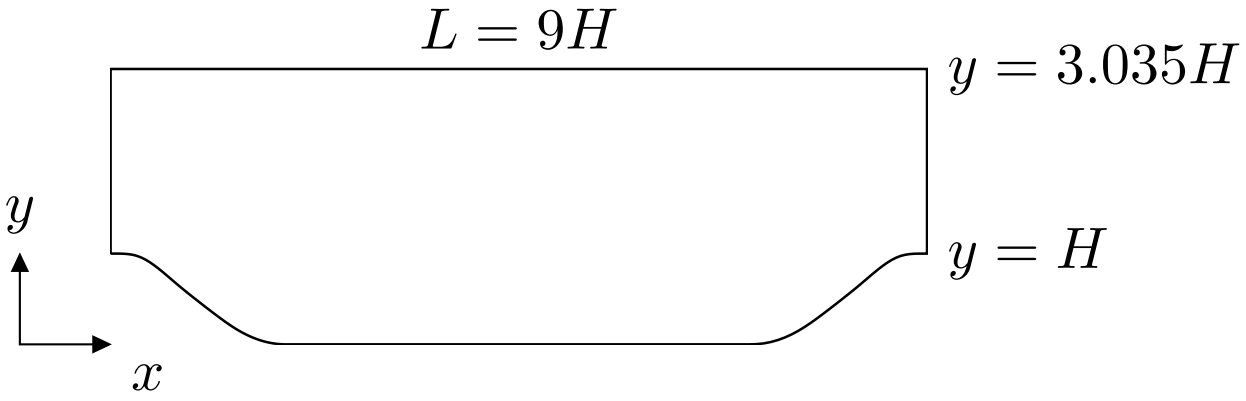
\begin{figure}
\centering
\begin{tikzpicture}[xscale=0.6, yscale=0.6]
\begin{axis}
[x=1cm,y=1cm,xmin=0,xmax=9,ymin=0,
axis x line=none,
axis y line=none
]
\addplot [mark=none,thick]file {grid_hill.dat};
\end{axis}
\node [above] at (4.5,3.035) {$L=9H$};
\node [right] at (9.0,3.035) {$y=3.035H$};
\node [right] at (9.0,1) {$y=H$};


\draw [myarrow-myarrow] (-1,1) -- (-1,0) -- (0,0);
\node [below right] at (0,0) {$x$};
\node [above] at (-1,1) {$y$};

\end{tikzpicture}
\caption{The geometry of the hill.}
\label{hill-geom}
\end{figure}

\begin{figure}
\centering
\includegraphics[scale=0.33,clip=]{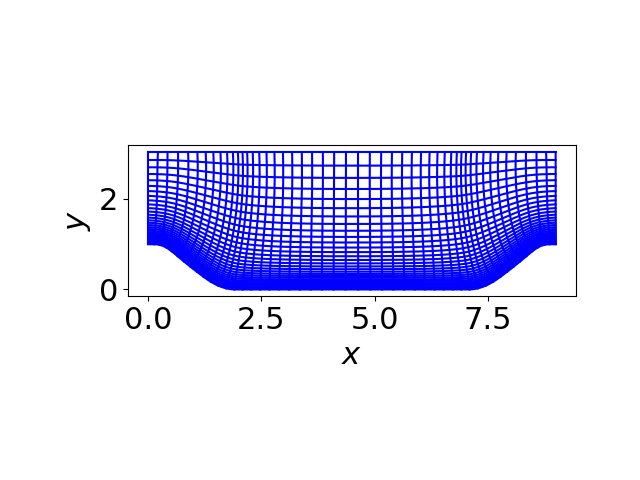}
\caption{The grid for the hill flow. Every $4^{th}$ grid line is shown.}
\label{hill-grid}
\end{figure}

\begin{figure}
\centering
\begin{subfigure}[t]{0.5\textwidth}
\centering
\includegraphics[scale=0.28,clip=]{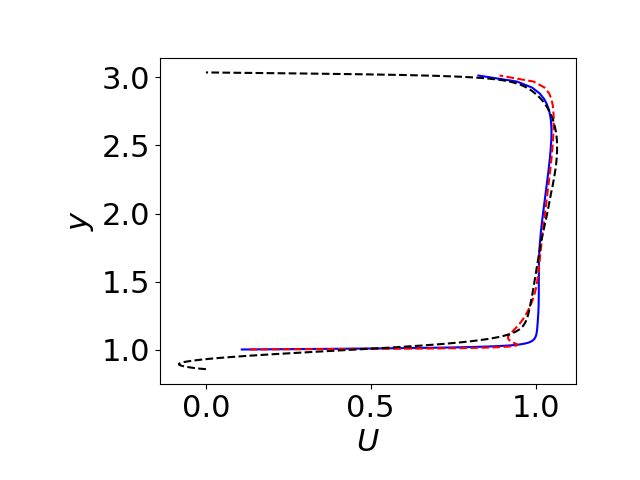}
\caption{$x=0.05$.}
\label{u05-hill}
\end{subfigure}%
\begin{subfigure}[t]{0.5\textwidth}
\centering
\includegraphics[scale=0.28,clip=]{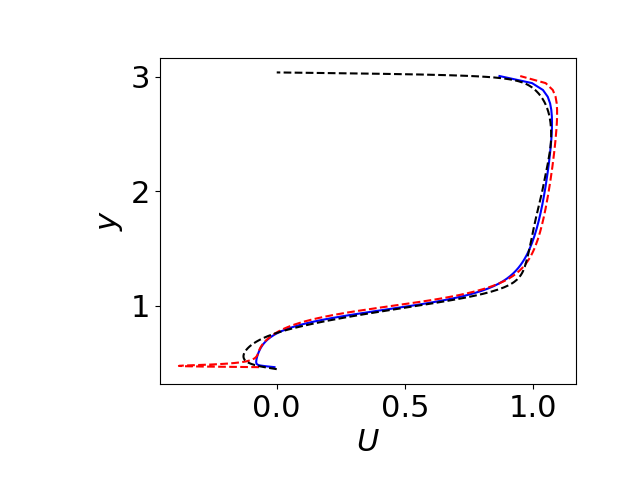}
\caption{$x=1$.}
\label{u1-hill}
\end{subfigure}
\begin{subfigure}[t]{0.5\textwidth}
\centering
\includegraphics[scale=0.28,clip=]{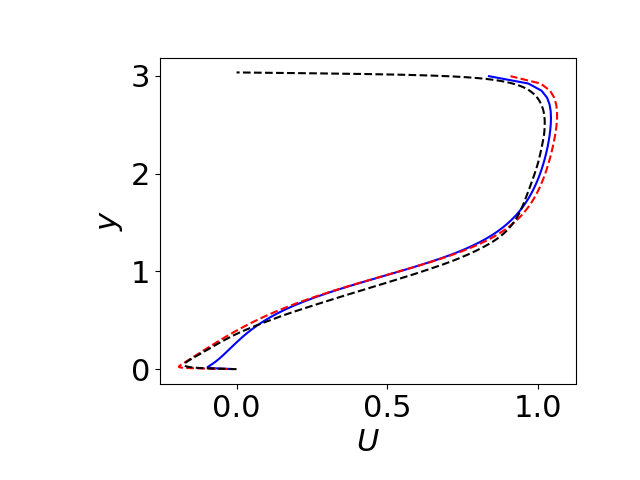}
\caption{$x=3$.}
\label{u3-hill}
\end{subfigure}%
\begin{subfigure}[t]{0.5\textwidth}
\centering
\includegraphics[scale=0.28,clip=]{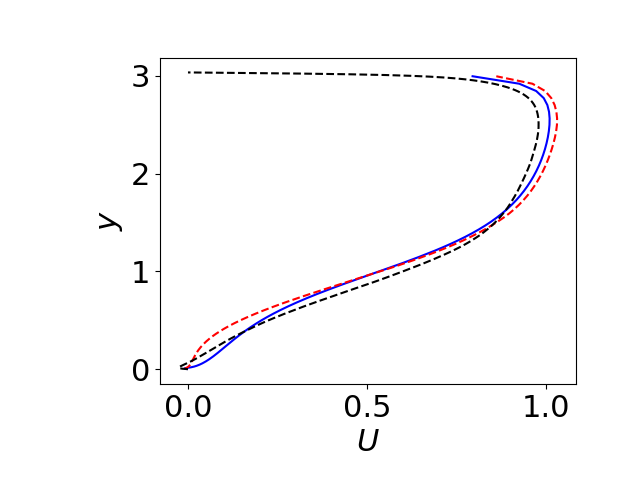}
\caption{$x=4$.}
\label{u4-hill}
\end{subfigure}
\begin{subfigure}[t]{0.5\textwidth}
\centering
\includegraphics[scale=0.28,clip=]{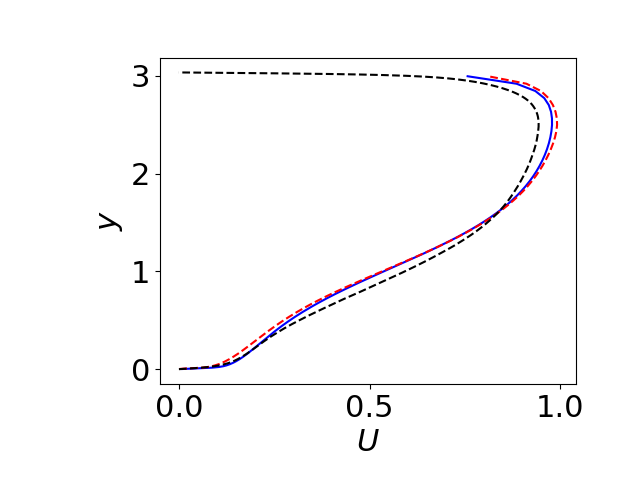}
\caption{$x=5$.}
\label{u5-hill}
\end{subfigure}%
\begin{subfigure}[t]{0.5\textwidth}
\centering
\includegraphics[scale=0.28,clip=]{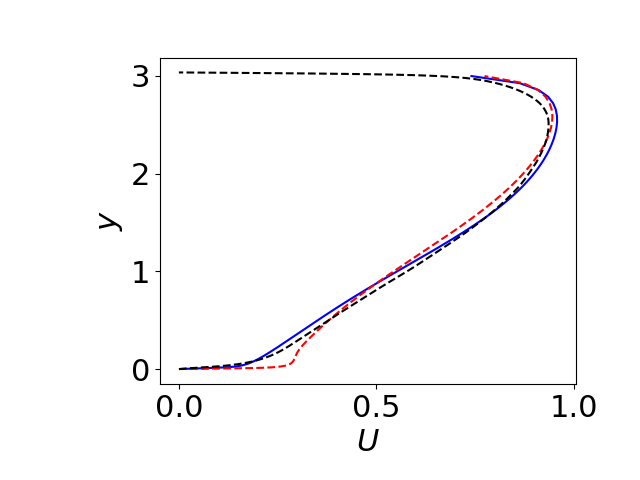}
\caption{$x=7$.}
\label{u7-hill}
\end{subfigure}
\caption{Hill flow. Velocity. \solidline: \earsmnn; \dashedline: \earsmlowre; 
\dashedblackline: DNS~\cite{krank:18}}
\label{hill-u}
\end{figure}

\begin{figure}
\centering
\begin{subfigure}[t]{0.5\textwidth}
\centering
\includegraphics[scale=0.28,clip=]{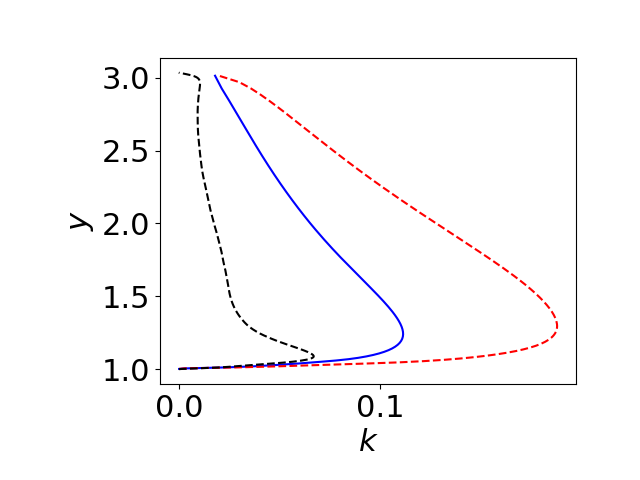}
\caption{$x=0.05$.}
\label{k05-hill}
\end{subfigure}%
\begin{subfigure}[t]{0.5\textwidth}
\centering
\includegraphics[scale=0.28,clip=]{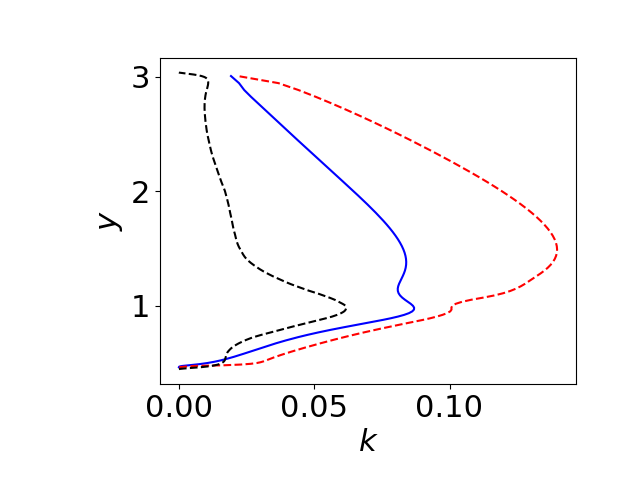}
\caption{$x=1$.}
\label{k1-hill}
\end{subfigure}
\begin{subfigure}[t]{0.5\textwidth}
\centering
\includegraphics[scale=0.28,clip=]{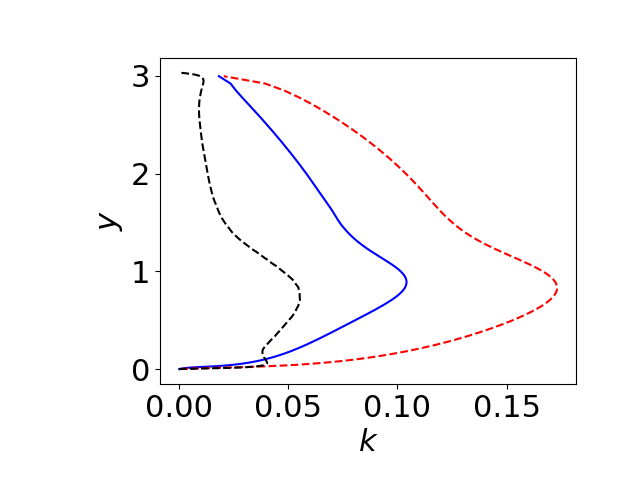}
\caption{$x=3$.}
\label{k3-hill}
\end{subfigure}%
\begin{subfigure}[t]{0.5\textwidth}
\centering
\includegraphics[scale=0.28,clip=]{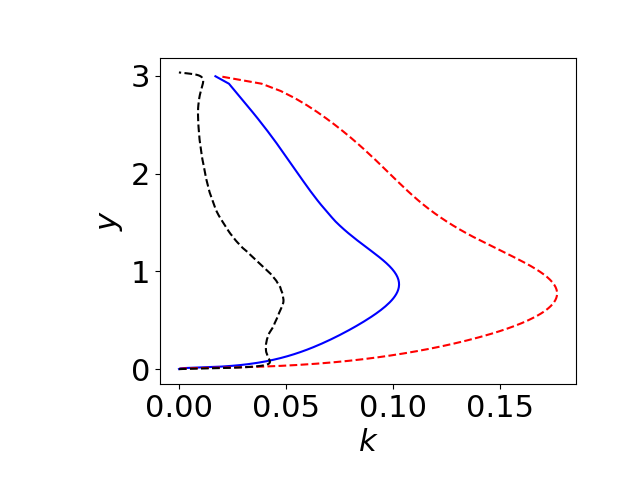}
\caption{$x=4$.}
\label{k4-hill}
\end{subfigure}
\begin{subfigure}[t]{0.5\textwidth}
\centering
\includegraphics[scale=0.28,clip=]{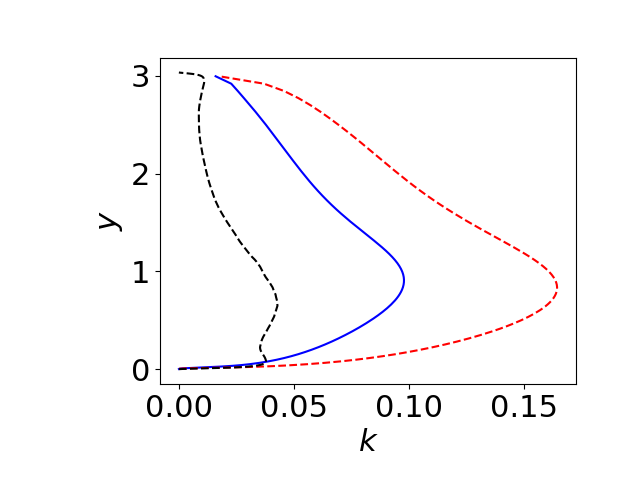}
\caption{$x=5$.}
\label{k5-hill}
\end{subfigure}%
\begin{subfigure}[t]{0.5\textwidth}
\centering
\includegraphics[scale=0.28,clip=]{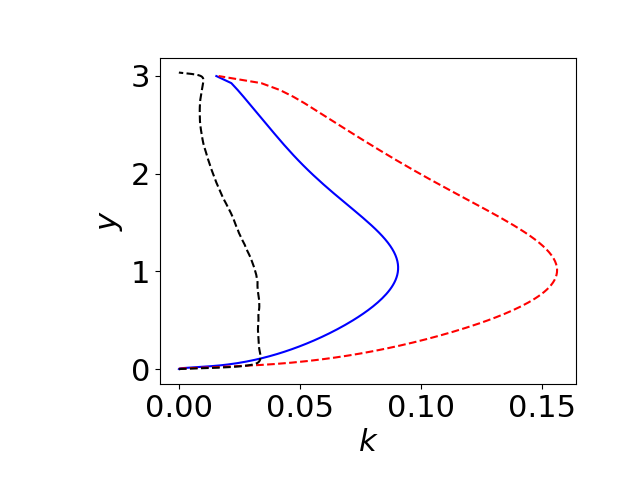}
\caption{$x=7$.}
\label{k7-hill}
\end{subfigure}
\caption{Hill flow. Turbulent kinetic energy. \solidline: \earsmnn; \dashedline: \earsmlowre; 
\dashedblackline: DNS~\cite{krank:18}}
\label{hill-k}
\end{figure}

\begin{figure}
\centering
\begin{subfigure}[t]{0.5\textwidth}
\centering
\includegraphics[scale=0.28,clip=]{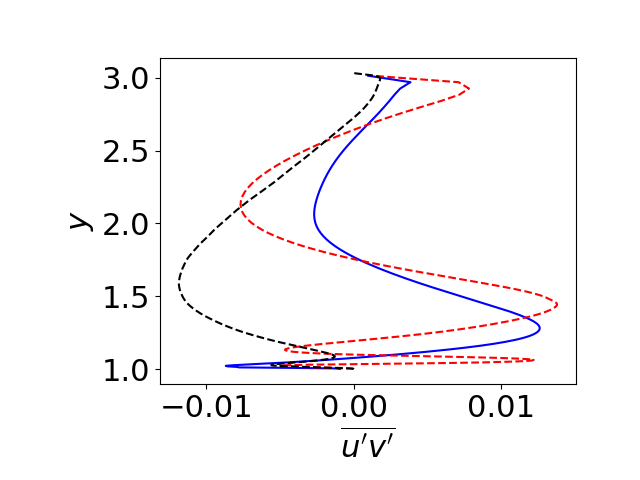}
\caption{$x=0.05$.}
\label{uv05-hill}
\end{subfigure}%
\begin{subfigure}[t]{0.5\textwidth}
\centering
\includegraphics[scale=0.28,clip=]{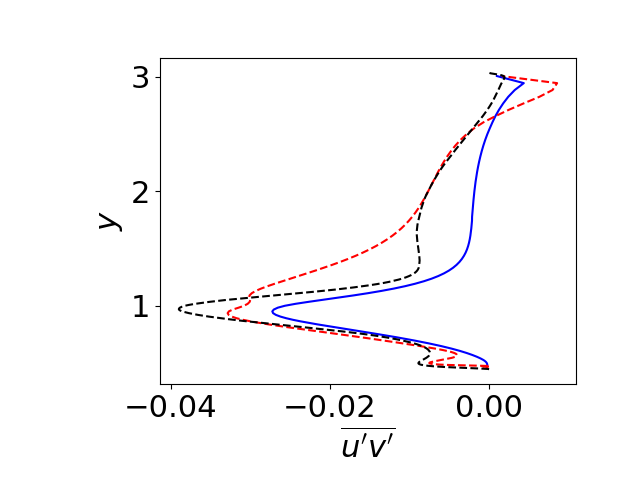}
\caption{$x=1$.}
\label{uv1-hill}
\end{subfigure}
\begin{subfigure}[t]{0.5\textwidth}
\centering
\includegraphics[scale=0.28,clip=]{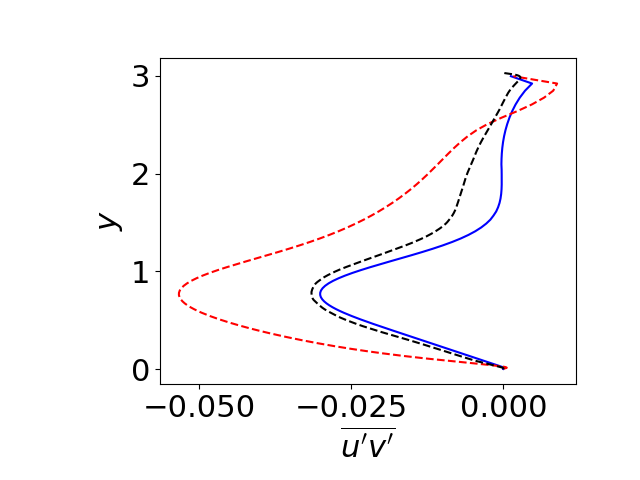}
\caption{$x=3$.}
\label{uv3-hill}
\end{subfigure}%
\begin{subfigure}[t]{0.5\textwidth}
\centering
\includegraphics[scale=0.28,clip=]{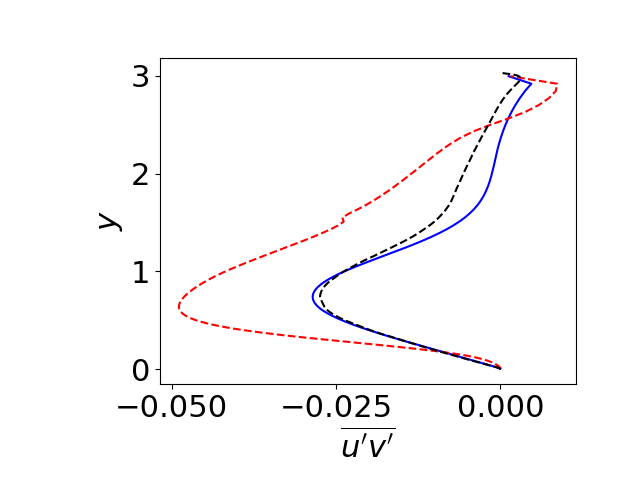}
\caption{$x=4$.}
\label{uv4-hill}
\end{subfigure}
\begin{subfigure}[t]{0.5\textwidth}
\centering
\includegraphics[scale=0.28,clip=]{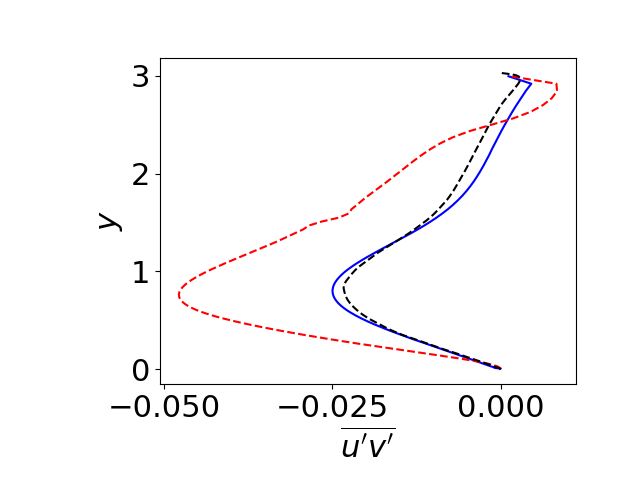}
\caption{$x=5$.}
\label{uv5-hill}
\end{subfigure}%
\begin{subfigure}[t]{0.5\textwidth}
\centering
\includegraphics[scale=0.28,clip=]{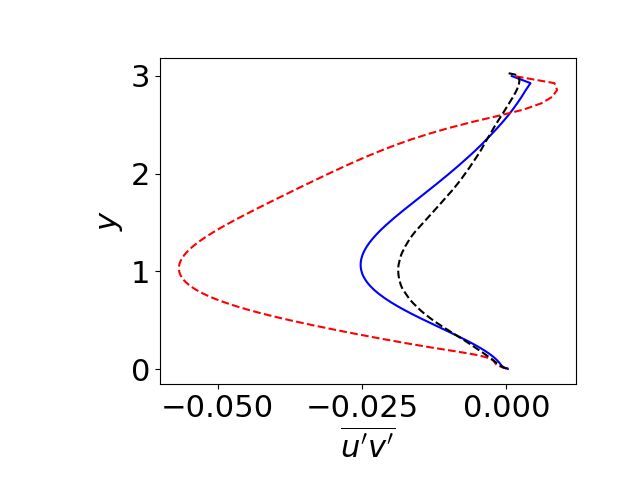}
\caption{$x=7$.}
\label{uv7-hill}
\end{subfigure}
\caption{Hill flow. Turbulent shear stresses. \solidline: \earsmnn; \dashedline: \earsmlowre; 
\dashedblackline: DNS~\cite{krank:18}}
\label{hill-uv}
\end{figure}

\begin{figure}
\centering
\begin{subfigure}[t]{0.5\textwidth}
\centering
\includegraphics[scale=0.28,clip=]{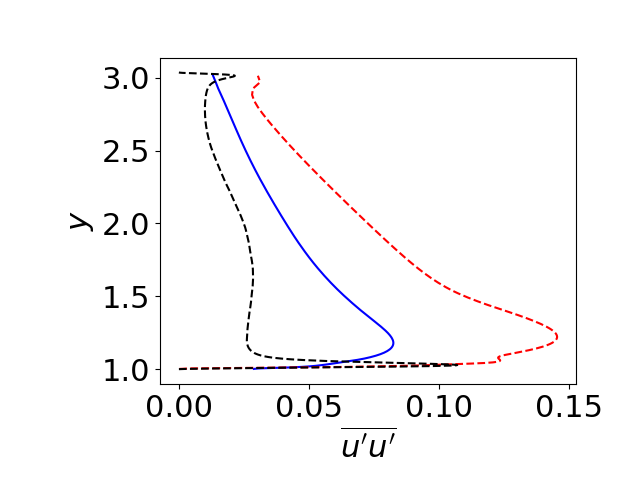}
\caption{$x=0.05$.}
\label{uu05-hill}
\end{subfigure}%
\begin{subfigure}[t]{0.5\textwidth}
\centering
\includegraphics[scale=0.28,clip=]{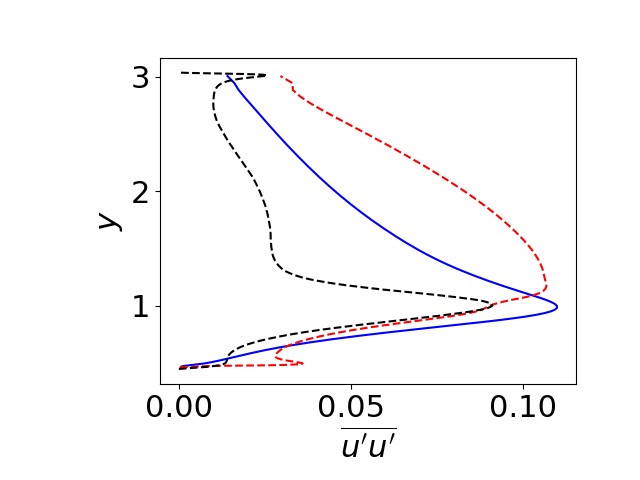}
\caption{$x=1$.}
\label{uu1-hill}
\end{subfigure}
\begin{subfigure}[t]{0.5\textwidth}
\centering
\includegraphics[scale=0.28,clip=]{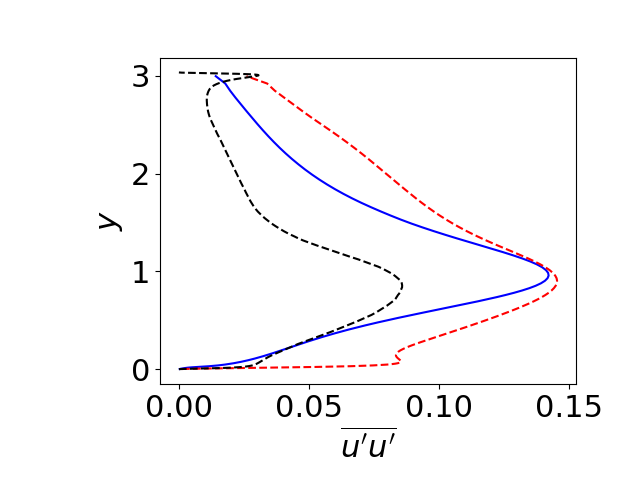}
\caption{$x=3$.}
\label{uu3-hill}
\end{subfigure}%
\begin{subfigure}[t]{0.5\textwidth}
\centering
\includegraphics[scale=0.28,clip=]{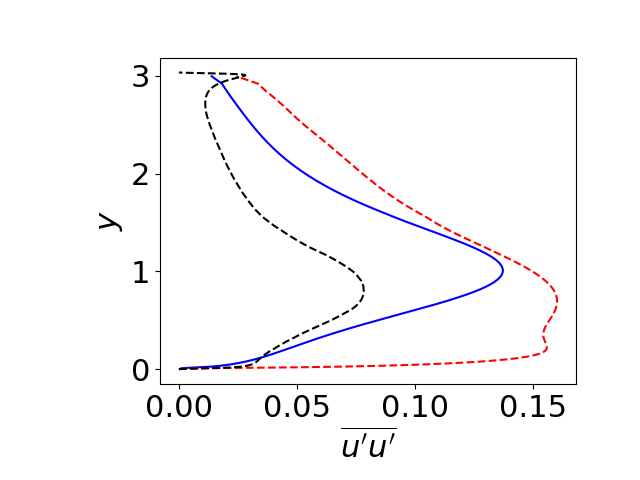}
\caption{$x=4$.}
\label{uu4-hill}
\end{subfigure}
\begin{subfigure}[t]{0.5\textwidth}
\centering
\includegraphics[scale=0.28,clip=]{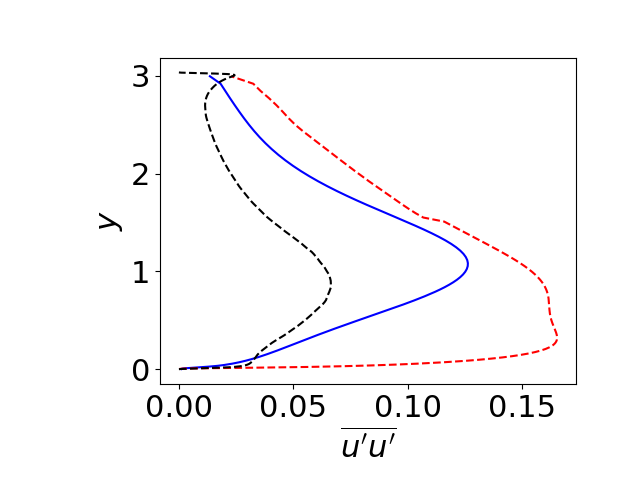}
\caption{$x=5$.}
\label{uu5-hill}
\end{subfigure}%
\begin{subfigure}[t]{0.5\textwidth}
\centering
\includegraphics[scale=0.28,clip=]{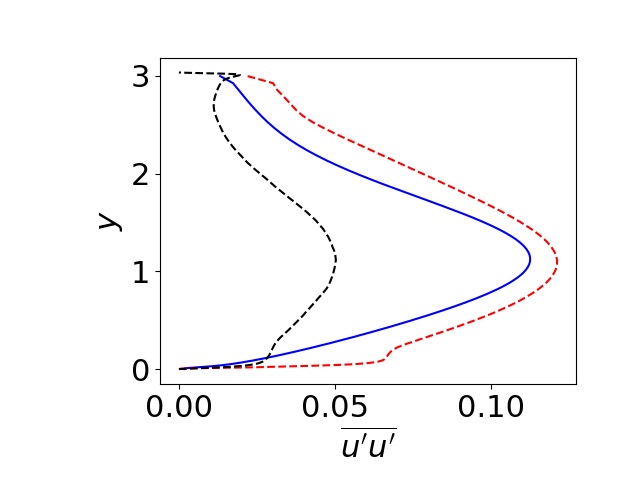}
\caption{$x=7$.}
\label{uu7-hill}
\end{subfigure}
\caption{Hill flow. Turbulent streamwise normal stresses. \solidline: \earsmnn; \dashedline: \earsmlowre; 
\dashedblackline: DNS~\cite{krank:18}}
\label{hill-uu}
\end{figure}

\begin{figure}
\centering
\begin{subfigure}[t]{0.5\textwidth}
\centering
\includegraphics[scale=0.28,clip=]{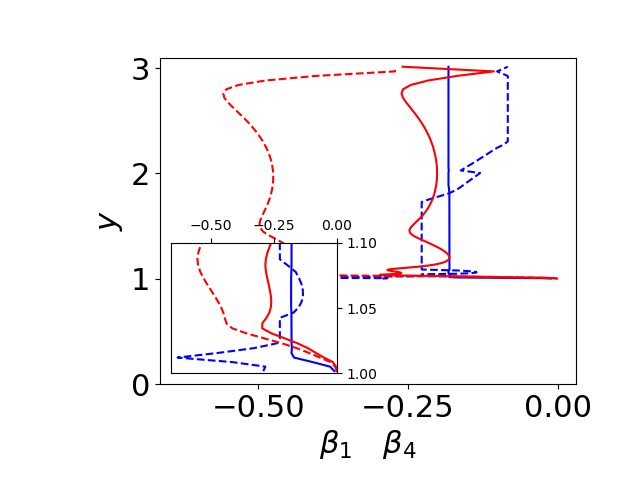}
\caption{$x=0.05$.}
\label{beta-05-hill}
\end{subfigure}%
\begin{subfigure}[t]{0.5\textwidth}
\centering
\includegraphics[scale=0.28,clip=]{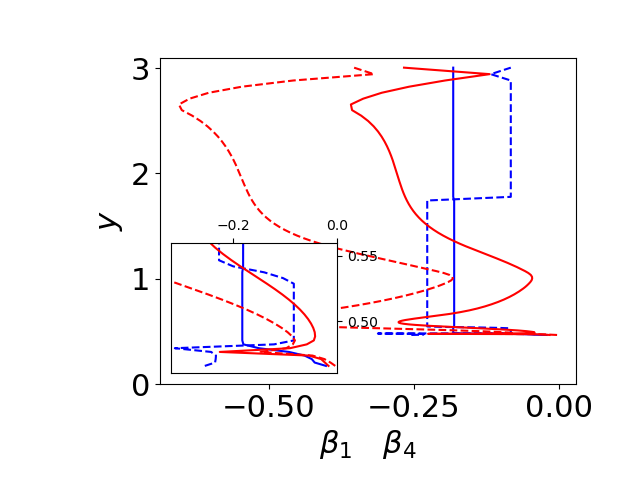}
\caption{$x=1$.}
\label{beta-1-hill}
\end{subfigure}
\begin{subfigure}[t]{0.5\textwidth}
\centering
\includegraphics[scale=0.28,clip=]{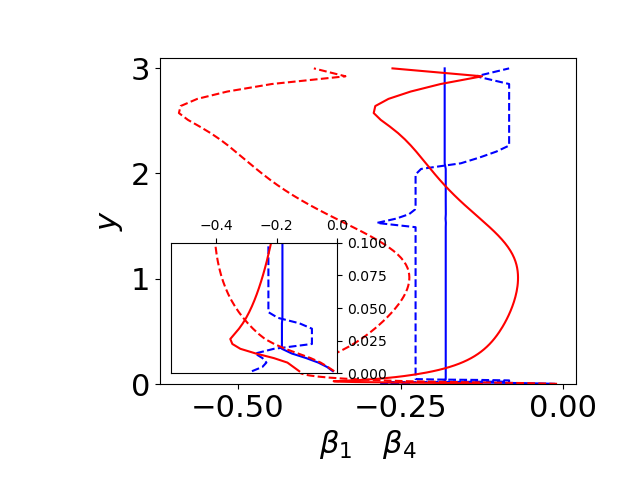}
\caption{$x=3$.}
\label{beta-3-hill}
\end{subfigure}%
\begin{subfigure}[t]{0.5\textwidth}
\centering
\includegraphics[scale=0.28,clip=]{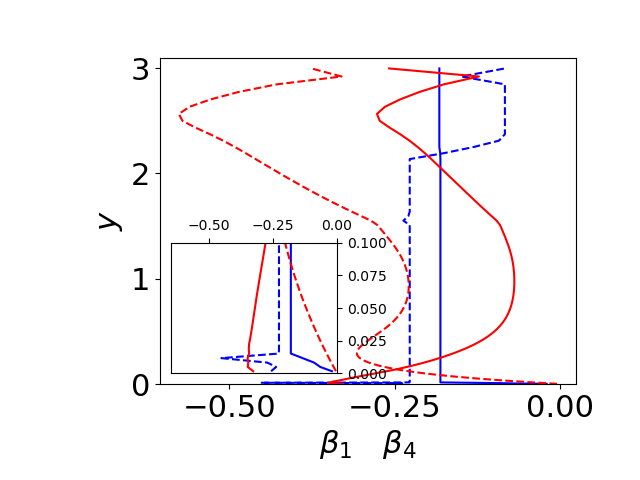}
\caption{$x=4$.}
\label{beta-4-hill}
\end{subfigure}
\begin{subfigure}[t]{0.5\textwidth}
\centering
\includegraphics[scale=0.28,clip=]{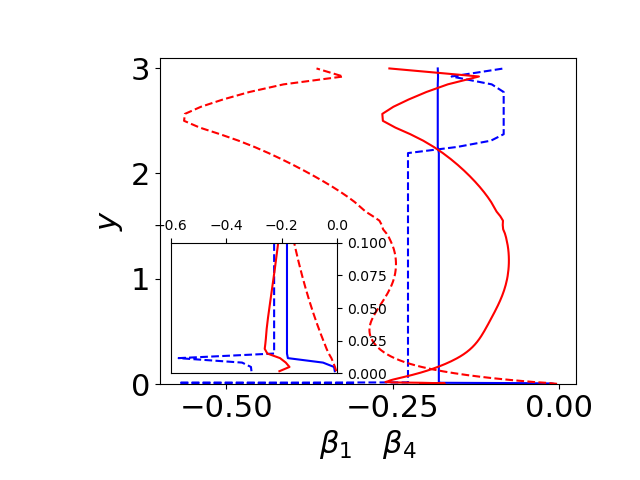}
\caption{$x=5$.}
\label{beta-5-hill}
\end{subfigure}%
\begin{subfigure}[t]{0.5\textwidth}
\centering
\includegraphics[scale=0.28,clip=]{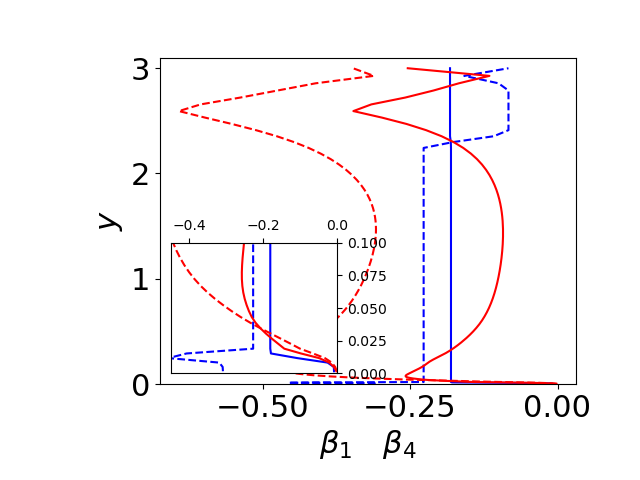}
\caption{$x=7$.}
\label{beta-7-hill}
\end{subfigure}
\caption{Hill flow. $\beta$ coefficients. \solidline: $\beta_1$, \earsmnn;
\dashedblueline: $\beta_4$, \earsmnn;
\solidredline: $\beta_1$, low-Re EARSM; 
\dashedline:  $\beta_4$, low-Re EARSM.}
\label{hill-beta}
\end{figure}

\begin{figure}
\centering
\begin{subfigure}[t]{0.5\textwidth}
\centering
\includegraphics[scale=0.28,clip=]{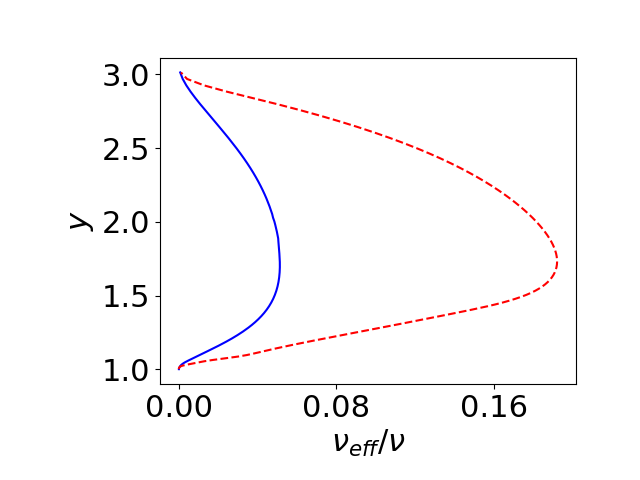}
\caption{$x=0.05$.}
\label{vist_earsm-05-hill}
\end{subfigure}%
\begin{subfigure}[t]{0.5\textwidth}
\centering
\includegraphics[scale=0.28,clip=]{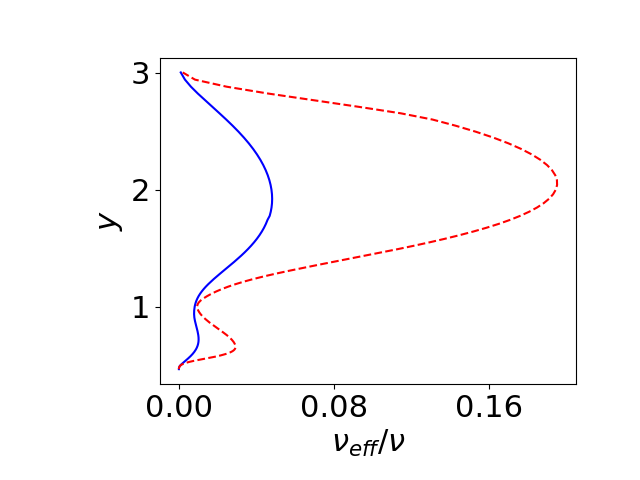}
\caption{$x=1$.}
\label{vist_earsm-1-hill}
\end{subfigure}
\begin{subfigure}[t]{0.5\textwidth}
\centering
\includegraphics[scale=0.28,clip=]{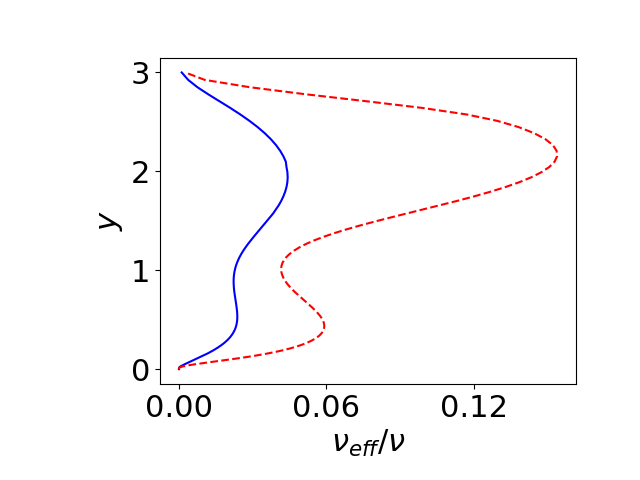}
\caption{$x=3$.}
\label{vist_earsm-3-hill}
\end{subfigure}%
\begin{subfigure}[t]{0.5\textwidth}
\centering
\includegraphics[scale=0.28,clip=]{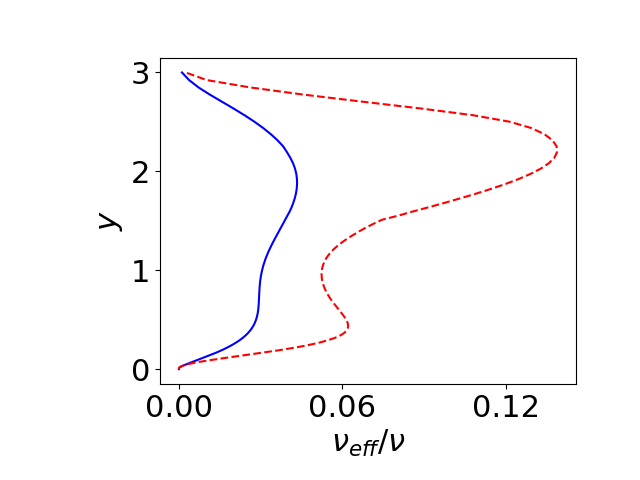}
\caption{$x=4$.}
\label{vist_earsm-4-hill}
\end{subfigure}
\begin{subfigure}[t]{0.5\textwidth}
\centering
\includegraphics[scale=0.28,clip=]{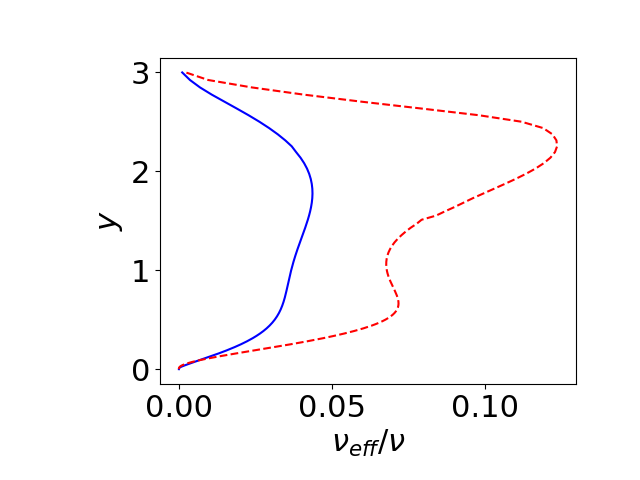}
\caption{$x=5$.}
\label{vist_earsm-5-hill}
\end{subfigure}%
\begin{subfigure}[t]{0.5\textwidth}
\centering
\includegraphics[scale=0.28,clip=]{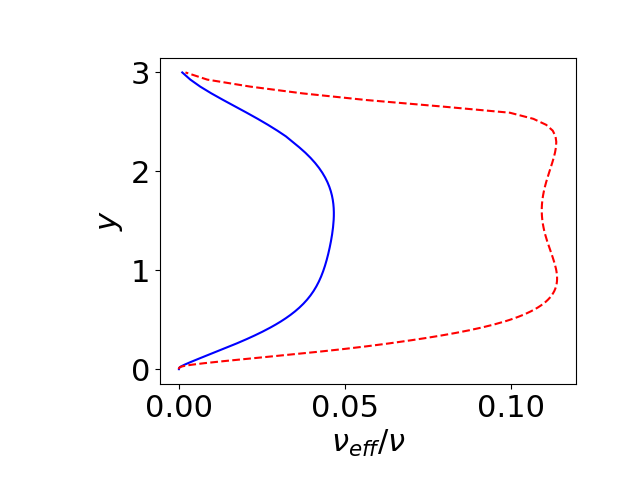}
\caption{$x=7$.}
\label{vist_earsm-7-hill}
\end{subfigure}
\caption{Hill flow. Effective turbulent viscosity, see Eq.~\ref{nu-eff}.
\solidline: \earsmnn; \dashedline: \earsmlowre.} 
\label{hill-vist}
\end{figure}

\begin{figure}
\centering
\begin{subfigure}[t]{0.5\textwidth}
\centering
\includegraphics[scale=0.28,clip=]{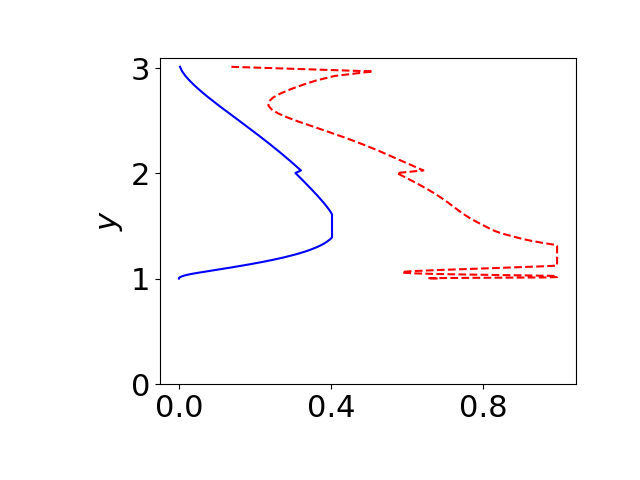}
\caption{$x=0.05$.}
\label{vist-over-y-05-hill}
\end{subfigure}%
\begin{subfigure}[t]{0.5\textwidth}
\centering
\includegraphics[scale=0.28,clip=]{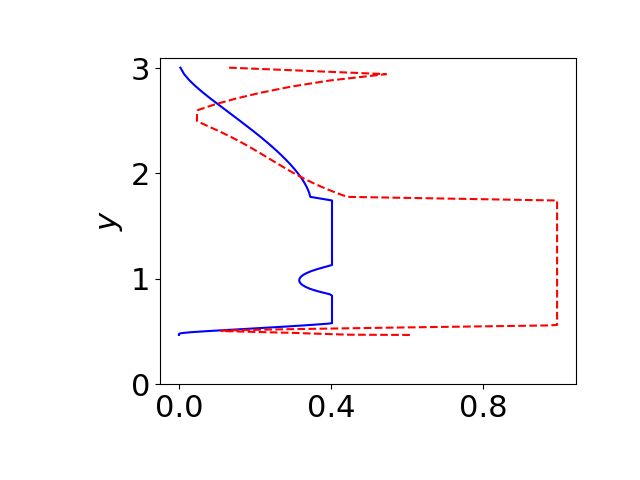}
\caption{$x=1$.}
\label{vist-over-y-1-hill}
\end{subfigure}
\begin{subfigure}[t]{0.5\textwidth}
\centering
\includegraphics[scale=0.28,clip=]{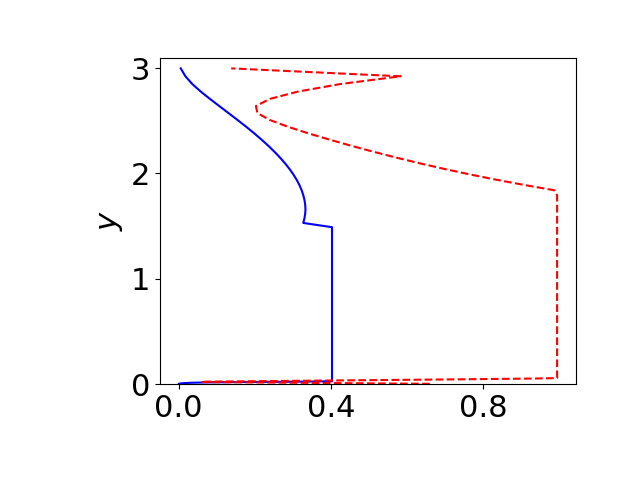}
\caption{$x=3$.}
\label{vist-over-y-3-hill}
\end{subfigure}%
\begin{subfigure}[t]{0.5\textwidth}
\centering
\includegraphics[scale=0.28,clip=]{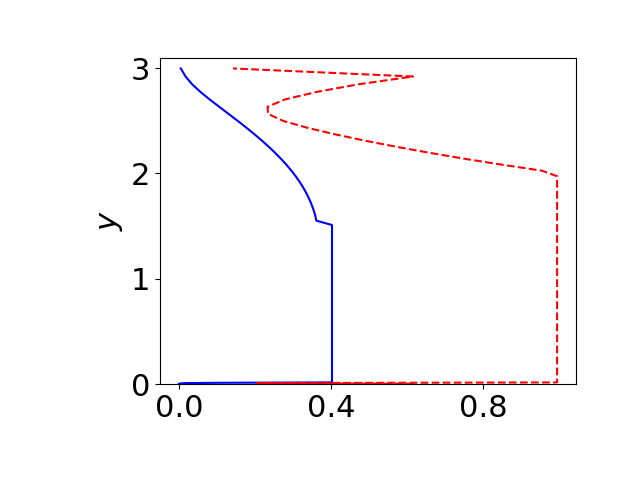}
\caption{$x=4$.}
\label{vist-over-y-4-hill}
\end{subfigure}
\begin{subfigure}[t]{0.5\textwidth}
\centering
\includegraphics[scale=0.28,clip=]{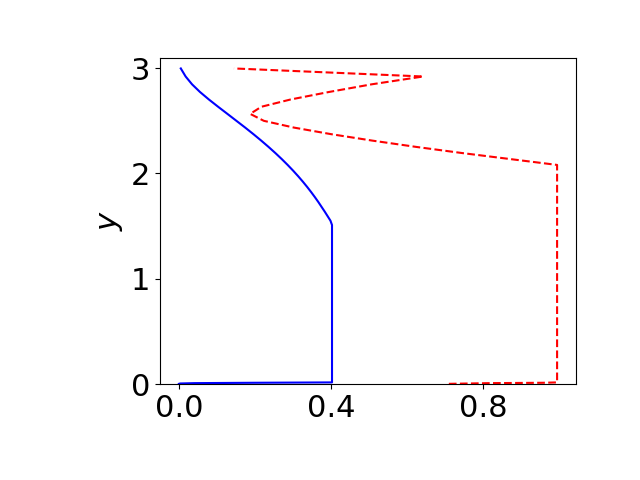}
\caption{$x=5$.}
\label{vist-over-y-5-hill}
\end{subfigure}%
\begin{subfigure}[t]{0.5\textwidth}
\centering
\includegraphics[scale=0.28,clip=]{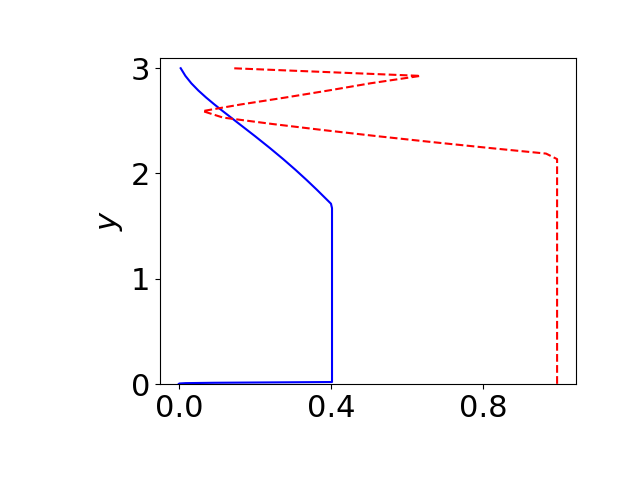}
\caption{$x=7$.}
\label{vist-over-y-7-hill}
\end{subfigure}
\caption{Hill flow. Input parameters. \solidline: $\nu_t/(y u_\tau)$;  \dashedline:  $\tau_{tot}/u_\tau^2$.}
\label{hill-vist-over-y}
\end{figure}

\subsection{Hill flow.}
    
The final test case is the flow over a two-dimensional periodic hill, see Fig.~\ref{hill-geom}. 
This flow is simulated using \pycalc.
Figure~\ref{hill-grid} presents the grid.
The size of the domain is  $9H \times 3.035H \times H$
in the streamwise ($x$) and  the wall-normal ($y$) direction ($z$), respectively.
 The Reynolds number is  $Re_H=10\, 600$ based on the
hill height, $H$,  and the bulk velocity $U_b$ at the top of the hill. 
Periodic boundary conditions
are used in the $x$ direction. 
 Slip conditions are prescribed in the $z$ direction.

Unsteady simulations are carried out marching to steady-state conditions. The time step is set 
to $0.01$ which gives a maximum CFL of $0.4$. 
Two global iterations (solving $\bar{u}$, $\bar{v}$, $\bar{w}$, $k$ and $\omega$) are carried out each time step.
The flow is solved over $20\, 000$ time steps which corresponds to approximately $22$ through-flows;
the flow variables are time-averaged over the last $100$ time steps.
As mentioned at the end of Section~\ref{sec:NN-model},
oscillations
appear in the residual stresses (see Eq.~\ref{mom1}). They are filtered using  a Gaussian one-dimensional
filter, see Appendix~\ref{sec:gauss-filter}.

A wall function is used at the upper  wall for the hill flow. It is  based on  \reich
\begin{eqnarray}
\label{reich}
\frac{\bar{u}_P}{u_\tau} \equiv U_P^+ =  \nonumber  \\
\frac{1}{\kappa} \ln(1-0.4y_P^+)+7.8\left[ 1-\exp\left(-y_P^+/11\right) - 
(y_P^+/11)\exp\left(-y_P^+/3\right)\right]
\end{eqnarray}

The friction velocity is then obtained by re-arranging Eq.~\ref{reich} and solving the implicit equation
\begin{eqnarray}
\label{ustar-reich}
u_\tau  - \bar{u}_P\left\{ 
\ln(1-0.4y_P^+)/\kappa+\right . \nonumber  \\
\left . 7.8\left[ 1-\exp\left(-y_P^+/11\right) - 
(y_P^+/11)\exp\left(-y_P^+/3\right)\right]\right\}^{-1} = 0
\end{eqnarray}
using the Newton-Raphson method \verb+scipy.optimize.newton+ in Python.
$\bar{u}_P$ and $y_P^+ = u_\tau y/\nu$ denote the
wall-parallel velocity and non-dimensional wall distance, respectively,
at the first wall-adjacent cells.
The boundary condition for the wall-parallel velocity is the shear stress boundary condition, $\rho u_\tau^2$.
The turbulent kinetic energy, $k$,
 and its specific dissipation, $\omega$,  are set at the wall-adjacent cells centers as
\begin{equation*}
\begin{split}
C_\mu^{-1/2} u_\tau^2:&\;  k \; \rm{equation}\\
\frac{u_\tau}{\kappa y}:&\;  \omega\;  \rm{equation}
\end{split}
\end{equation*}
where $\kappa=0.4$.

The bulk velocity is kept constant by adjusting $\a$ in Eq.~\ref{mom1} at each time step and iteration.
The coefficient in Eq.~\ref{mom1} is computed as
\begin{equation}
\label{alpha}
\a^n = \a^{n-1} + 0.001(U_{T} - 2U_b^{n-1} + U_b^{n})
\end{equation}
where $U_{T}=1$ is the target bulk velocity at the hill crest and $n$ is the time step number.

Figure \ref{hill-u} -- \ref{hill-uu}  compare the predicted velocities, the turbulent kinetic energies, the shear stresses 
and the streamwise normal stresses   with DNS. The velocity field (Fig.~\ref{hill-u}) predicted by  \earsmnn\ is in general better than
that predicted by the \earsmlowre. The turbulent kinetic energies (Fig.~\ref{hill-k}) are over-predicted by both models, 
although less so by the \earsmnn\ model. 
The predicted shear stress are much better predicted by the \earsmnn\ model which is expected 
since this model also gives a better velocity field. It  may be noted that the sign of predicted shear stresses 
actually has the wrong  sign at $x=0.05$. This was also found in \cite{davidson-pinn:26}. The reason is probably that the transport
effects of the stresses is strong which is not accounted for by the EARSM models. The streamwise normal stress (Fig.~\ref{hill-uu})
are over-predicted by both models. This is expected since both models give too high a turbulent kinetic energy, see Fig.~\ref{hill-k}

The $\beta_1$ and $\beta_4$ coefficients are presented in Fig.~\ref{hill-beta}. It can be seen that 
the $\beta_1$ coefficient is constant except close to the lower wall.
It is equal to  $-0.18$  (its minimum value, see Table~\ref{min-max}) 
in $95\%$ of the cells. 
The \earsmlowre\ model gives a much larger magnitude of $\beta_1$ than the \earsmnn\ model.
The magnitudes are largest 
near the upper (slip) wall. This gives a much larger predicted turbulent viscosity by the \earsmlowre\  model
than with the \earsmnn\ model, see Fig.~\ref{hill-vist}. This is also the case in the center region 
for the three channel flows but not for the
flat-plate boundary layer flow (not shown). The reason why this does not occur for the flat-plate boundary layer flow is that
the turbulent kinetic energy goes to zero at the far-field boundary but it does not go to zero at a symmetry plane.
When $k$ goes towards zero in the far-field region, so does $\nu_{eff}$ in both EARSM models, see Eq.~\ref{nu-eff}.

The \earsmnn\ model gives a small fluctuation in the $\beta_4$ coefficient at $x=0.05$ ($y\simeq 2$),  $x=3$ ($y\simeq 1.6$)
   and $x=4$ ($y\simeq 1.6$). 
The reason is that these are the locations
of two cells in the $y$ direction  where the nearest wall switches 
between the lower and top wall
and hence  the friction velocity used in both input parameters, 
$\tau_{tot}/u_\tau^2$ and $\nu_t/(y u_\tau)$, is different for these two cells
see Eq.~\ref{tau-tot}. These fluctuations are also visible in the input parameter $\nu_t/(y u_\tau)$ in
 Figs.~\ref{vist-over-y-05-hill} -- \ref{vist-over-y-4-hill}.

The   $\beta_4$ coefficient with the \earsmnn\ model exhibits rather large gradients in the upper half of the domain.
The large gradients occur because of large gradient in one or both input parameters, see Fig.~\ref{hill-vist-over-y}.

Finally, Fig.~\ref{hill-vist-over-y} shows the input parameters. In the lower part  of the domain  (between $y \lesssim 1.5$
and $y \lesssim 2.3$ depending on $x$ location and input parameter) they are both limited by the their maximum values
$0.38$ and $0.995$, see Table~\ref{min-max}.

\begin{figure}
\centering
\begin{subfigure}[t]{0.5\textwidth}
\centering
\includegraphics[scale=0.28,clip=]{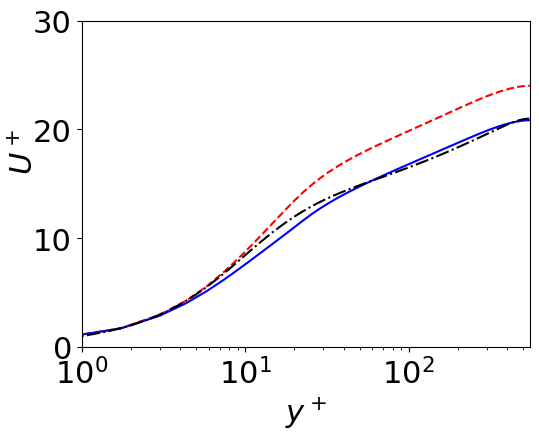}
\caption{Channel flow, $Re_\tau = 550$.}
\label{550-0.18}
\end{subfigure}%
\begin{subfigure}[t]{0.5\textwidth}
\centering
\includegraphics[scale=0.28,clip=]{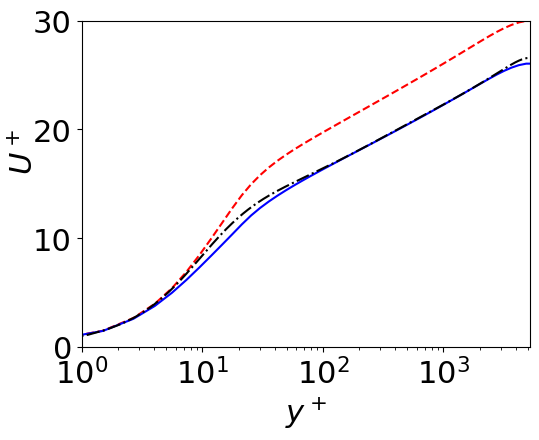}
\caption{Channel flow, $Re_\tau = 5\, 200$.}
\label{5200-0.18}
\end{subfigure}
\begin{subfigure}[t]{0.5\textwidth}
\centering
\includegraphics[scale=0.28,clip=]{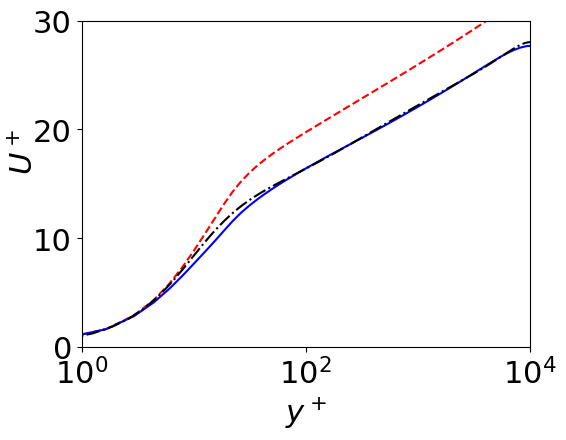}
\caption{Channel flow, $Re_\tau = 10\, 000$.}
\label{10000-0.18}
\end{subfigure}%
\begin{subfigure}[t]{0.5\textwidth}
\centering
\includegraphics[scale=0.28,clip=]{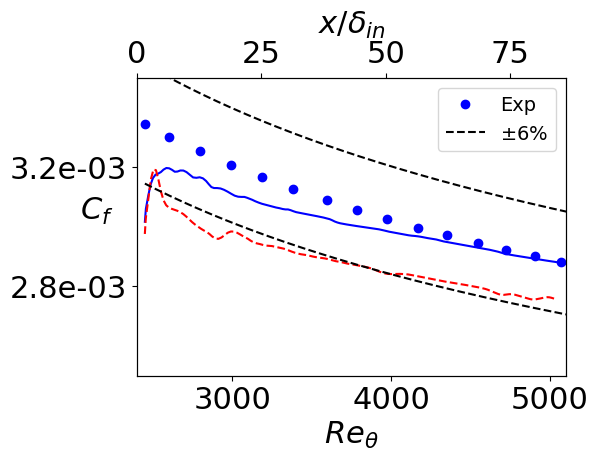}
\caption{Flat-plate boundary layer.}
\label{bound-0.18}
\end{subfigure}
\caption{Simulations with $\beta_1 = -0.18$. \solidline: \earsmnn;  \dashedline:  \earsmlowre\;
\dashdottedline: DNS.}
\label{beta-0.18}
\end{figure}

\subsection{The EARSM models with $\beta_1=-0.18$}

We have seen that the lower limit $\beta_1=-0.18$, see Table~\ref{min-max} is active in all flows and in almost in the entire 
domains, see Figs.~\ref{beta1-550}, \ref{beta1-5200}, \ref{beta1-10000}, \ref{beta1-bound} and   \ref{hill-beta}.
Figure~\ref{beta-0.18} presents the velocity profiles and skin friction for the channel flows and the flat-plate 
boundary layer flow using $\beta_1=-0.18$ in both EARSM models. 
The \earsmnn\ model  gives results that are in excellent  agreement with DNS and experiments.
The predictions with the \earsmlowre\ are worse than the baseline \earsmlowre, see Figs.~\ref{u-550}, 
 \ref{u-5200}, \ref{u-10000} and \ref{cf-bound}.
The turbulent stresses are almost identical for the \earsmnn\ model  with $\beta_1 = -0.18$ 
and the baseline \earsmnn\ model (not shown).
For the hill flow, the \earsmnn\ model with $\beta_1 = -0.18$ and the baseline \earsmnn\ model give identical velocity profiles 
and turbulent stresses within a line width  (not shown).

\subsection*{Conflict of interest}

I confirm that there are no conflicts of interest.

\subsection*{Acknowledgement}

This work was financed by Chalmers University of Technology.

\section{Conclusions}

In the standard EARSM model the anisotropic Reynolds stress tensor is obtained from an explicit
expression involving the normalized strain-rate and vorticity tensors. In two dimensions, 
this expression includes two or three $\beta$
coefficients which are computed analytically by solving a third-order algebraic equation. 

Instead of solving this analytical  algebraic equation,  we develop
in the present study
a Neural Network (NN) model in order to predict the three $\beta$
coefficients. In addition to this NN model, the under-lying \kompinn\ includes another three NN models
for three coefficient in the $k$ and $\omega$ equations. The input parameters for all four NN models
are $\tau_{tot}/u_\tau^2$ and $\nu_t/(y u_\tau)$. The new model is called the \earsmnn\ model.

The \earsmnn\ model is compared with a \earsmlowre\ model in three fully-developed channel flows
($Re_\tau = 550$, $5 \,200$ and $10\, 000$), the flat-plate boundary layer flow and the two-dimensional,
periodic flow over a hill ($Re_H = 10\, 600$). The new \earsmnn\ model performs in general better than the
\earsmlowre\ model. The normal stresses are much better predicted for channel flow at $Re_\tau = 5 \,200$ and $10\, 000$.
At $Re_\tau = 550$, the \earsmlowre\ model gives slightly better normal Reynolds stresses.
The skin friction in the flat-plate boundary layer is better predicted with the new model. 
In the hill flow the \earsmnn\ model gives a considerably better mean flow 
than the \earsmlowre\ model. 

In the hill flow simulations, it is found that the NN model in the \earsmnn\ model
 produces oscillations in the residual
turbulent stresses. This is very critical since the  divergence of this Reynolds stress tensor
 appears in the source term in the right side of the discretized matrix
equation in the momentum equation. A Gaussian filter is employed to filter-out these oscillation in the residual
turbulent stresses.

The $\beta$ coefficients predicted with the NN model in the CFD code
in the \earsmnn\ model are limited to the minimum and maximum values
found when training the NN model. We find that the lower limit of $\beta_1 = -0.18 $ is activated in all flows in almost the
entire flow regions. New simulations were carried out computing $\beta_2$ and $\beta_4$ with the NN model but using
a constant  $\beta_1 = -0.18 $. This model is found to give excellent agreement for all channel flows and
the flat-plate boundary layer, better than the baseline \earsmnn\ model. For the hill flow, the baseline \earsmnn\ model
and the \earsmnn\ model with $\beta_1=-0.18$ give identical results (within a line width).

\newpage

\appendix
\section{The standard EARSM}

\label{appendix:EARSM}

Note that the last term in Eq.~\ref{ams-lrr-appendix} is zero if $c_2$ is set to $5/9$~\cite{taulbee:92}.
  Equation~\ref{ams-lrr-appendix} can be
written as~\cite{wallin:johansson:00}
\begin{equation}
\label{earsm0}
\begin{split}
Na_{ij} & = -A_1 \sbs_{ij}  + (a_{ik}\Obs_{kj} - \Obs_{ik}a_{kj})  -A_2\left( \sbs_{ik} a_{kj}  + a_{ik} \sbs_{kj}
- \23 \delta_{ij}  \sbs_{mn} a_{nm}  \right) \\
 \sbs_{ij}   &= T  \sbb_{ij},  \quad \Obs_{ij}  = T \Ob_{ij}, 
\quad T =\max\left\{\frac{1}{C_\mu\omega},6\left(\frac{\nu}{C_\mu k \omega}\right)^{1/2}\right\}
\end{split}
\end{equation}
where
\begin{equation}
\label{A1-A4}
\begin{split}
N = A_3 + A_4 \frac{P^k}{\e}, \quad A_1 = 1.54, \quad A_2 = 0.37, \quad A_3 = 1.45, \quad A_4 = 2.89
\end{split}
\end{equation}
Recall that multiplying Eq.~\ref{ams-lrr-appendix} by $9/4$  gives $A_3 = 9(c_1 - 1)/4$ and $A_4 = 9/4$~\cite{davidson:MoF-url}.
In order to get an explicit form of Eq.~\ref{earsm0}, 
Girimaji~\cite{girimaji:96a,girimaji:ICASE}  and Wallin \& Johansson~\cite{wallin:johansson:00,wallin:johansson:96}, formulated
$a_{ij}$ in terms of the non-dimensional strain-rate tensor ($\sbs_{ij}$) and the non-dimensional
vorticity tensor ($\Obs_{ij}$). In 2D, it reads~\cite{pope:75}
\begin{equation}
\label{asm-general-appendix0}
 a_{ij}  = \beta_1 \sbs_{ij}  + 
\beta_2\left(\sbs_{ik}\sbs_{kj} -\frac{1}{3} \sbs_{mn}\sbs_{nm} \delta_{ij}\right) +
\beta_4(\sbs_{ik}\Obs_{kj}- \Obs_{ik}\sbs_{kj})
\end{equation}
By inserting Eq.~\ref{asm-general-appendix0} in Eq.~\ref{earsm0}, 
Girimaji~\cite{girimaji:96a,girimaji:ICASE}  and Wallin \& Johansson~\cite{wallin:johansson:00} 
derived an analytical equation for $N$ which in 2D reads~\cite{wallin:johansson:00}
 (a detailed derivation is given in \cite[Appendix AF]{davidson:MoF-url})
\begin{equation}
\label{beta1-4-earsm}
\begin{split}
\beta_1 = -\frac{A_1N}{Q}, \quad 
\beta_2 = 2\frac{A_1A_2}{Q}, \quad 
\beta_4 = -\frac{A_1}{Q}, \quad  Q = N^2 -2II_\Omega -\23 A_2^2II_S
\end{split}
\end{equation}
where $N$ is given by the cubic equation
\begin{equation}
\label{earms-analyt}
\begin{split}
N^3 &- A_3N^2 - \left(\left(A_1A_4 + \23 A_2^2\right)II_S+2II_\Omega\right)N 
+2A_3\left(\f13 A_2^2 II_S +II_\Omega\right) = 0 \\
II_S &= \sbs_{mn}\sbs_{nm}, \quad II_\Omega = \Obs_{mn}\Obs_{nm}. 
\end{split}
\end{equation}
Equation~\ref{earms-analyt} can be solved analytically.
The analytical solution for the positive root  reads~\cite{wallin:johansson:00}
\begin{equation}
\label{earsm19}
N = \left\{\begin{array}{llll}
&\frac{A_3}{3} +  \left(P_1+\sqrt{P_2}\right)^{1/3}  + \text{sign}  \left(P_1-\sqrt{P_2}\right) \left|P_1-\sqrt{P_2}\right|^{1/3} , P_2 \ge 0\\
&\frac{A_3}{3} +  2\left(P_1^2-P_2\right)^{1/6}   \cos \left[\frac{1}{3}  \arccos\left( \frac{P_1}{\sqrt{P_1^2 - P_2}}\right)\right], P_2 < 0
\end{array}
\right .
\end{equation}
where 
\begin{equation*}
\label{earsm20}
\begin{split}
P_1&=\left(\frac{A_3}{27}+\left(\frac{A_1A_4}{6}-\frac{2}{9}A_2^2\right) II_S-\23 II_\Omega\right)A_3\\
P_2&=P_1^2 - \left(\frac{A_3}{9}+\left(\frac{A_1A_4}{3}+\frac{2}{9}A_2^2\right) II_S+\23 II_\Omega\right)^3\\
\end{split}
\end{equation*}

It should be noted that the term including $\beta_4$ in Eq.~\ref{asm-general-appendix0}
does not contribute to the production term, $P^k = 2k a_{ij} \sbb_{ij}$,  in the  $k$ equation, i.e.
\begin{equation}
\label{general1}
\begin{split}
\sbs_{ij} (\sbs_{ik}\Obs_{kj} - \Obs_{ik}\sbs_{kj})  =
 \sbs_{ji}\sbs_{ik}\Obs_{kj} - \sbs_{kj}\sbs_{ji} \Obs_{ik} 
\end{split}
\end{equation}
%
because the products of the symmetric tensors ($\sbss_{jk}, \sbss_{ki}$) and the skew-symmetric
tensors ($\Obs_{kj}, \Obs_{ik}$) are zero, i.e.
\begin{equation}
\label{sym-skew}
\sbss_{jk}\Obs_{kj}\equiv \sbs_{jm}\sbs_{mk}\Obs_{kj}=0, \quad \sbss_{ki} \Obs_{ik}\equiv\sbs_{km}\sbs_{mi}\Obs_{ik}=0
\end{equation}
Also the contribution of the term including $\beta_2$ in Eq.~\ref{asm-general-appendix0} to the production term is zero. 
 We can express it (in 2D) as \cite[Section AF]{davidson:MoF-url}
\begin{equation}
\label{T0-T2-1}
\begin{split}
\sbs_{ij}\left(\sbs_{ik}\sbs_{kj} -\frac{1}{3} \sbs_{mn}\sbs_{nm} \delta_{ij}\right) = 
 \sbs_{ij}\left( \frac{1}{6} \delta_{ij} \sbss_{kk}\right)  = \frac{1}{6} \sbs_{ij} \delta_{ij}II_S = 0
\end{split}
\end{equation}

As mentioned in \cite[Chapter 11.9]{pope:book} (see also \cite[Section AF]{davidson:MoF-url}), 
the term including $\beta_2$ in Eq.~\ref{asm-general-appendix0} is in two-dimensional flow
a scalar and hence it can be absorbed into the isotropic part of the stress tensor, i.e. it can be included in the pressure term.

Finally, recall that terms which are quadratic in $\sbs_{ij}$ or $\Obs_{ij}$ 
 should not be included in Eq.~\ref{asm-general-appendix0} because of the Cayley-Hamilton theorem, see
\cite[Section AF]{davidson:MoF-url}.
It can be seen that the $\beta_2$ term in  Eq.~\ref{asm-general-appendix0} is indeed included although 
it is quadratic in $\sbs_{ij}$ (i.e. $\sbss_{ij}=
\sbs_{ik}\sbs_{kj}$) and hence (in two-dimensions) is not independent of $\sbs_{ij}$ according to Cayley-Hamilton theorem.
The reason why it is included is that it replaces another tensor, 
$\frac{1}{6} \delta_{ij}II_S $, see Ref.~\cite{pope:75} and  Eq.~\ref{T0-T2-1}.
 This additional term (i.e. $\beta_2 \neq 0$)   makes $a_{33}\neq 0$, see Eq.~\ref{uij-channel}.

\section{NN model}

\label{appendix-NN-model}

\begin{lstlisting}[basicstyle=\fontsize{8}{8}\selectfont\ttfamily,caption={NN model for 
the \earsmnn. It can be downloaded~\citep{davidson-earsm:27}},captionpos=b,label={EARSM-PINN_NN}]
import numpy as np
import torch 
import sys 
import torch.nn as nn
import torch.optim as optim
from sklearn.model_selection import train_test_split
from sklearn.preprocessing import MinMaxScaler
from joblib import dump, load

#########  The neural network model: start ################################

class MyNet_earsm(nn.Module):

    def __init__(self):
        
        super(MyNet_earsm, self).__init__()

# 2 hidden layers
        self.input   = nn.Linear(2, 50) # axis 0: dimension of X; axis 1: number of inputs
        self.hidden1 = nn.Linear(50, 50)
        self.hidden2 = nn.Linear(50, 3) # axis 0: dimension of y; axis 1: number of outputs

    def forward(self, x):
        x = nn.functional.relu(self.input(x))
        x = nn.functional.relu(self.hidden1(x))
        x = self.hidden2(x)

        return x


def train_loop(model, loss_fn, optimizer):

    for n in range(0,len(X_train_tensor[:,0])):

      pred = model(X_train_tensor[n,:])
      loss = loss_fn(pred, y_train_tensor[n,:])

# Backpropagation
      optimizer.zero_grad()  # set all gradients from previous epoch to zero 
      loss.backward()
      optimizer.step()


def test_loop(model, loss_fn, loss_min):

    test_loss = 0

    pred = model(X_test_tensor)
# item(): Returns the value of this tensor as a standard Python number. This only works for tensors with one element
    test_loss = loss_fn(pred, y_test_tensor)
    test_loss = test_loss.detach().numpy()


# Print the loss every epoch
    loss_min = np.minimum(test_loss,loss_min)
    torch.set_printoptions(precision=4)
    print(f"Epoch {epoch+1}, Learning Rate: {learning_rate:.2e}, Loss: {test_loss:.2e}, Loss_min: {loss_min:.2e}")

    return test_loss, loss_min

#########  The neural network modules: end ################################

viscos = 1/10000

# load data predicted by the k-omega-PINN-NN model
########################### 10000
name = 'pythons-rans-code-RANS-open/channel-10000-half-channel-NN-PINN-from-channel-NN-vist-over-y-uv_tot-2nd-submission-t_int-3000/'
data_k_omega=np.loadtxt(str(name) + 'y_u_k_eps_uv_10000-RANS-half-channel.txt')
y_k_omega=data_k_omega[:,0]
yplus_k_omega= y_k_omega/viscos
u_k_omega=data_k_omega[:,1]
k_k_omega=data_k_omega[:,2]
eps_k_omega=data_k_omega[:,3]
uv_k_omega=-data_k_omega[:,4]
dudy_k_omega= np.gradient(u_k_omega,y_k_omega)
tau_k_omega=np.maximum(k_k_omega/eps_k_omega,6*(viscos/eps_k_omega)**0.5)
omega = eps_k_omega/k_k_omega/0.09
vist = k_k_omega/omega

vist_over_y = vist/y_k_omega
uv_tot = np.abs(-(vist+viscos)*dudy_k_omega)

# load DNS data
DNS_mean=np.genfromtxt(str(name) + 'P10k.txt',comments="%")
y_DNS=DNS_mean[:,0]
uu_DNS=DNS_mean[:,3]**2
vv_DNS=DNS_mean[:,4]**2
ww_DNS=DNS_mean[:,5]**2
uv_DNS=DNS_mean[:,6]**2

# interpolate DNS data to k-omega grid
uu_DNS = np.interp(y_k_omega, y_DNS, uu_DNS)
vv_DNS = np.interp(y_k_omega, y_DNS, vv_DNS)
ww_DNS = np.interp(y_k_omega, y_DNS, ww_DNS)
uv_DNS = np.interp(y_k_omega, y_DNS, uv_DNS)

# compute anisotropic Reynolds stresses
a11_DNS=uu_DNS/k_k_omega-0.66666
a22_DNS=vv_DNS/k_k_omega-0.66666
a33_DNS=ww_DNS/k_k_omega-0.66666
a12_DNS=uv_k_omega/k_k_omega


# Array for storing b1, b2, b4
b1_DNS=2*a12_DNS/tau_k_omega/dudy_k_omega  
b2_DNS=6*(a11_DNS+a22_DNS)/tau_k_omega**2/dudy_k_omega**2 
b4_DNS=(a22_DNS-a11_DNS)/tau_k_omega**2/dudy_k_omega**2 

c = np.array([b1_DNS,b2_DNS,b4_DNS])

# transpose the target vector to make it a column vector  
y = c.transpose()

# re-shape
uv= uv_tot.reshape(-1,1)
vist_over_y= vist_over_y.reshape(-1,1)
# scalers
scaler_uv = MinMaxScaler()
scaler_vist_over_y = MinMaxScaler()
# create input matrix X
X=np.zeros((len(uv),2))
X[:,0] = scaler_vist_over_y.fit_transform(vist_over_y)[:,0]
X[:,1] = scaler_uv.fit_transform(uv)[:,0]

# split the feature matrix and target vector into training and validation sets
# test_size=0.2 means we reserve 20% of the data for validation
# random_state=42 is a fixed seed for the random number generator, ensuring reproducibility

indices = np.arange(len(X))
X_train, X_test, y_train, y_test, index_train, index_test = train_test_split(X, y, indices,test_size=0.2,shuffle=True,random_state=42)

# Set up hyperparameters
learning_rate = 0.1  
epochs = 10000
#epochs = 3

############################# training starts here #########################

# convert the numpy arrays to PyTorch tensors with float32 data type
X_train_tensor = torch.tensor(X_train, dtype=torch.float32)
y_train_tensor = torch.tensor(y_train, dtype=torch.float32)
X_test_tensor = torch.tensor(X_test, dtype=torch.float32)
y_test_tensor = torch.tensor(y_test, dtype=torch.float32)

# Instantiate a neural network
neural_net = MyNet_earsm()

# Initialize the loss function
loss_fn = nn.MSELoss()

# Choose optimizer
optimizer = torch.optim.SGD(neural_net.parameters(), lr=learning_rate)

loss_v = np.zeros(epochs)

loss_min = 1e30

for epoch in range(epochs):
    train_loop(neural_net, loss_fn, optimizer)
    test_loss, loss_min = test_loop(neural_net, loss_fn, loss_min)
    loss_v[epoch] = test_loss

print("Done!")

############################# training ends here #########################

preds = neural_net(X_test_tensor)

# convert from tensor to numpy
c_NN = preds.detach().numpy()

b1=c_NN[:,0]
b2=c_NN[:,1]
b4=c_NN[:,2]

# save model to disk
filename = 'model.pth'
torch.save(neural_net, filename)
dump(scaler_uv,'model-scaler-uv-tot.bin')
dump(scaler_vist_over_y,'model-scaler-vist_over_y.bin')

b1_min = np.min(b1)
b1_max = np.max(b1)
b2_min = np.min(b2)
b2_max = np.max(b2)
b4_min = np.min(b4)
b4_max = np.max(b4)
vist_over_y_min = np.min(vist_over_y)
vist_over_y_max = np.max(vist_over_y)
uv_tot_min = np.min(uv_tot)
uv_tot_max = np.max(uv_tot)

# save min/max to disk
np.savetxt('min-max.txt', [b1_min, b1_max, b2_min, b2_max, b4_min, b4_max, vist_over_y_min,vist_over_y_max, uv_tot_min, uv_tot_max] )
\end{lstlisting}

\section{Gaussian filter}

\label{sec:gauss-filter}

\begin{figure}
\captionsetup[subfigure]{aboveskip=-2pt,belowskip=-2pt}
\centering
\begin{subfigure}[t]{0.5\textwidth}
\captionsetup{width=0.8\textwidth}
\centering
\includegraphics[scale=0.27,clip=]{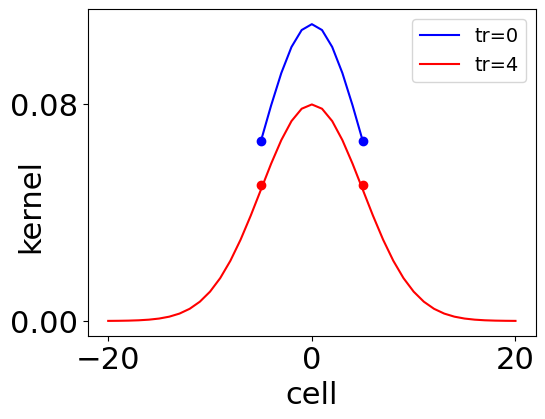}
\caption{Gaussian kernel. Bullets show $\sigma = \pm 5$ cells.}
\label{kernel}
\end{subfigure}%
\begin{subfigure}[t]{0.5\textwidth}
\centering
\captionsetup{width=0.8\textwidth}
\includegraphics[scale=0.27,clip=]{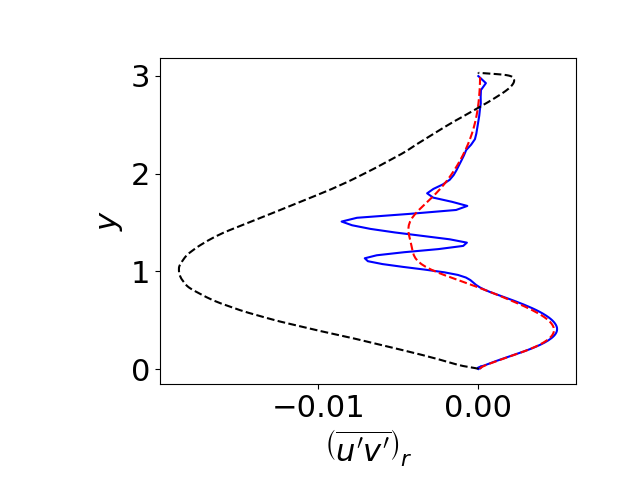}
\caption{Hill flow. $x=7$. Filtered and non-filtered residual shear stress.}
\label{gauss-stress}
\end{subfigure}
\caption{Applying a Gaussian filter to a residual  shear stress.}
\label{gauss-filer}
\end{figure}

We find that for the hill flow,  the NN model gives oscillations in the residual stresses.  Since the divergence
of the residual stresses appear in the momentum equations, see Eq.~\ref{mom1}, this quickly leads to infinite residuals
in the discretized equation system such as Eq.~\ref{matrix-eq}. The remedy is to apply a Gaussian one-dimensional
filter in the two grid directions, $I$ and $J$,  which roughly correspond to $x$ and $y$, see Fig.~\ref{hill-grid}.
The kernel, $G$, reads
\begin{equation}
G(k) = C_1 \exp\left[-\frac{1}{2} \left(\frac{k}{\sigma}\right)^2\right]
\end{equation}
where $\sigma$ denotes the filter width, $k$ is cell index $I$ or $J$ and
$C_1$ is the inverse of the integral of $G$ to ensure that 
\begin{equation}
C_1 \int^{\sigma + tr}_{-\sigma - tr}G(k) = 1
\end{equation}
Figure~\ref{kernel} shows $G$ with $\sigma=5$ truncated at $tr=0$ or $tr=4$.
The filtering consists of making a one-dimensional convolution integral (i.e. integrating over a sliding
window) of the kernel $G$ and  the residual stresses in $I$ and $J$ cell directions. For the residual shear stress, \texttt{uv3d},
the Python commands read (see \verb|calc_earsm.py| in~\cite{davidson-earsm:27})

\begin{verbatim}
    tr = 4.0
    uv3d = gaussian_filter1d(uv3d, axis=0,sigma=5,truncate=tr)
    uv3d = gaussian_filter1d(uv3d, axis=1,sigma=5,truncate=tr)
\end{verbatim}

We will now make a numerical experiment. We make a hill flow simulation using the \earsmnn\ model without
the Gaussian filter. The initial conditions are taken from the \earsmnn\ simulation in Section~\ref{results}.
We let the simulation run for $21$ time steps. Figure~\ref{gauss-stress} shows the residual stress after $21$ time steps
at $x=7$. As we can see, large oscillations appear. They will be much worse when we compute 
$- \frac{\D (\overline{u'v'})_{r} }{\D x_2}$ and add the term to the momentum equation (Eq.~\ref{mom1}).
If we let the simulation continue another three time steps 
we get infinite residuals
in the discretized equation system (Eq.~\ref{matrix-eq}). If -- on the other hand -- we apply the Gaussian
filter from time step $21$ and let the simulation run another $20\, 000$ time steps we get the same results
as in Figs.~\ref{hill-u} -- \ref{hill-uu}. Our numerical experiment proves  the importance of the Gaussian filter.

\section{Low-Reynolds number correlations for the EARSM coefficients}

\label{sec_low-re}

The derivation below is taken from~\cite[Section 3,1]{wallin:johansson:00}, but more details are provided and the
implementation differs.

Taylor expansion of the fluctuating velocities near the wall gives \cite[Section 11.14]{davidson:MoF-url} 
\begin{equation}
\label{uuvvww}
\begin{array}{lll}
\uu &= \overline{a_1^2} x_2^2 +\ldots &= {\cal O}(x_2^2)\\
\vv &= \overline{b_2^2} x_2^4 +\ldots &= {\cal O}(x_2^4)\\
\ww &= \overline{c_1^2} x_2^2 +\ldots &= {\cal O}(x_2^2)\\
\uv &= \overline{a_1 b_2} x_2^3 +\ldots &= {\cal O}(x_2^3)\\
k    &= \12 (\overline{a_1^2+c_1^2}) x_2^2 +\ldots &= {\cal O}(x_2^2)\\
\end{array}
\end{equation}
where the boundary condition at the wall, $v'_1 = v'_2= v'_3= 0$ and $\D  v'_2/\D x_2 = 0$ (from the continuity equation) have
been used. 
Inserting the low-Reynolds number expansion,  Eq.~\ref{uuvvww}, into the definition of the anisotropy tensor 
(Eq.~\ref{aij})  gives

\begin{equation}
\begin{split}
\label{a11-low-re}
a_{11} &= \frac{\uu}{k}  - \23 = \frac{2a_1^2}{a_1^2+c_1^2} - \23  +  {\cal O}(x_2) \\
a_{22} &= \frac{\vv}{k}  - \23 = \frac{2b_2^2}{a_1^2+c_1^2} x_2^2  - \23 = - \23   +  {\cal O}(x_2^2)\\
a_{12} &= \frac{\uv}{k} = \frac{2a_1 b_2}{a_1^2+c_1^2} x_2 +  {\cal O}(x_2^2)
\end{split}
\end{equation}
First, consider the shear anisotropy, $a_{12}$, which goes to zero at the wall. The high-Re number version does not 
(it is nearly constant) and hence $\beta_1$  -- which is linearly connected to $a_{12}$, see Eq.~\ref{uij-channel} -- 
is multiplied by a damping function 
\begin{equation*}
\beta_{1,low-Re} = f_1 \beta_1, \quad 
f_1 = 1 - \exp\left[-\frac{x_2^+}{A^+}\right], \quad A^+ = 26
\end{equation*}
where $f_1$ is the usual van Driest function and $f_1 =  {\cal O}(x_2)$.  
$\beta_{1,low-Re}$ replaces $\beta_1$ in 
Eq.~\ref{beta1-4-earsm}.

The normal components of $a_{ij}$ are multiplied by another  damping
function 
\begin{equation}
\label{a11-low-re-blend}
\begin{split}
a_{11,low-Re} &= f_2 a_{11} + (1-f_2)(a_k-\23) \\
a_{22,low-Re} &= f_2 a_{22} + (1-f_2)(-\23)
\end{split}
\end{equation}
where $a_k =   \frac{2a_1^2}{a_1^2+c_1^2}$
and $f_2=f_1^2$ which satisfies the boundary conditions at the wall, $f_2(0) = 0$ and $f_2'(0) = 0$,
as required for $\vv$ in Eq.~\ref{a11-low-re}. $a_{11,low-Re}$ and  $a_{22,low-Re}$ replace
$a_{11}$ and  $a_{22}$ in the residual stress tensor $(\vij)_{r}$  (Eq.~\ref{RANS}) as well as in the production
term, $P^k$ (Eq.~\ref{pk-earsm}) , in the $k$ and $\omega$ equations.

\end{document}